\documentclass[lettersize,journal]{IEEEtran}
\usepackage{amsmath,amsfonts}
\usepackage{algorithmic}
\usepackage{array}
\usepackage{xcolor}
\usepackage{textcomp}
\usepackage{stfloats}
\usepackage{url}
\usepackage{verbatim}
\usepackage{graphicx}
\usepackage{booktabs}
\usepackage{multirow}
\usepackage{microtype}
\usepackage[font=footnotesize]{subcaption}
\makeatletter
\renewcommand{\subsubsection}{\@startsection{subsubsection}{3}{\z@}
  {0.5ex plus 0.2ex minus 0.1ex}
  {0.2ex}
  {\normalfont\itshape}}
\makeatother

\newcommand{\figref}[1]{\hyperref[#1] {Fig.~\ref{#1}}}
\newcommand{\tref}[1]{\hyperref[#1]{Table~\ref*{#1}}}
\newcommand{\frefs}[2]{\hyperref[#1]{Figs.~\ref*{#1}} and \hyperref[#2]{\ref*{#2}}}

\def\BibTeX{{\rm B\kern-.05em{\sc i\kern-.025em b}\kern-.08em
    T\kern-.1667em\lower.7ex\hbox{E}\kern-.125emX}}
\usepackage{balance}
\usepackage[nolist,nohyperlinks]{acronym}

\acrodef{tx}[Tx]{transmitter}
\acrodef{rx}[Rx]{receiver}
\acrodef{bs}[BS]{base station}
\acrodef{ula}[ULA]{uniform linear array}
\acrodef{ofdm}[OFDM]{orthogonal frequency division multiplexing}
\acrodef{exo}[ExO]{extended object}
\acrodef{rcs}[RCS]{radar cross section}
\acrodef{aod}[AoD]{angle-of-departure}
\acrodef{aoa}[AoA]{angle-of-arrival}
\acrodef{isac}[ISAC]{integrated sensing and communication}
\acrodef{mimo}[MIMO]{multiple-input multiple-output}
\acrodef{5G}[5G]{fifth-generation}
\acrodef{nr}[NR]{new radio}
\acrodef{6G}[6G]{sixth-generation}
\acrodef{mmWave}[mmWave]{millimeter-wave}
\acrodef{gp}[GP]{Gaussian process}
\acrodef{rgp}[RGP]{recursive Gaussian process}
\acrodef{pse}[PSE]{periodic squared exponential}
\acrodef{2d}[2D]{two-dimensional}
\acrodef{3d}[3D]{three-dimensional}
\acrodef{esprit}[ESPRIT]{estimation of signal parameters via rotational invariance techniques}
\acrodef{svd}[SVD]{singular value decomposition}
\acrodef{mdl}[MDL]{minimum description length}
\acrodef{tls}[TLS]{total least squares}
\acrodef{fi}[FI]{Fisher information}
\acrodef{fim}[FIM]{Fisher information matrix}
\acrodef{efim}[EFIM]{equivalent Fisher information matrix}
\acrodef{los}[LoS]{line-of-sight}
\acrodef{nlos}[NLoS]{non-line-of-sight}
\acrodef{awgn}[AWGN]{additive white Gaussian noise}
\acrodef{qam}[QAM]{quadrature amplitude modulation}
\acrodef{ue}[UE]{user equipment}
\acrodef{ekf}[EKF]{extended Kalman filter}
\acrodef{kf}[KF]{Kalman filter}
\acrodef{ps}[PS]{point-scatterer}
\acrodef{cp}[CP]{cyclic prefix}
\acrodef{isi}[ISI]{inter-symbol interference}
\acrodef{dft}[DFT]{discrete Fourier transform}
\acrodef{music}[MUSIC]{multiple signal classification}
\acrodef{csi}[CSI]{channel state information}
\acrodef{crb}[CRB]{Cramér-Rao bound}
\acrodef{qos}[QoS]{quality of service}
\acrodef{rf}[RF]{radio frequency}
\acrodef{iou}[IoU]{intersection-over-union}
\acrodef{rmse}[RMSE]{root mean square error}
\acrodef{qam}[QAM]{quadrature amplitude modulation}
\acrodef{fov}[FoV]{field-of-view}
\acrodef{slam}[SLAM]{simultaneous localization and mapping}
\acrodef{rhm}[RHM]{random hypersurface model}
\acrodef{evd}[EVD]{eigenvalue decomposition}

\newcommand{\tx}{\mathrm{Tx}}
\newcommand{\rx}{\mathrm{Rx}}
\newcommand{\ue}{\mathrm{UE}}
\newcommand{\bss}{\mathrm{BS}}

\newcommand{\mrm}[1]{\mathrm{#1}}
\newcommand{\vect}[1]{%
  {%
    \renewcommand{\arraystretch}{0.5} 
    \begin{bmatrix} #1 \end{bmatrix}%
  }%
}
\newcommand{\mbf}[1]{\mathbf{#1}}
\newcommand{\mcl}[1]{\mathcal{#1}}
\newcommand{\mbb}[1]{\mathbb{#1}}
\newcommand{\bs}[1]{\boldsymbol{#1}}
\newcommand{\pd}[1]{\partial #1}
\newcommand{\pdl}[2]{\frac{\partial #1}{\partial #2}}
\newcommand{\pdd}[2]{\frac{\partial^2 #1}{\partial #2}}
\newcommand{\lp}[1]{\!\left( #1 \right)}
\newcommand{\lb}[1]{\!\left[ #1 \right]}
\newcommand{\lc}[1]{\!\left\{ #1 \right\}}

\let\oldin\in
\renewcommand{\in}{\!\oldin\!}
\newcommand{\dtx}{d_{\tx}^{k,\ell}}
\newcommand{\drx}{d_{\rx}^{k,\ell}}
\newcommand{\dbis}{d_{k,\ell}}
\newcommand{\kl}{{k,\ell}}
\newcommand{\klh}{{k,\ell ^H}}

\newcommand{\sss}[1]{{\scriptscriptstyle #1}}

\usepackage[
  colorlinks = true,
  linkcolor  = blue,
  citecolor  = blue,
  urlcolor   = blue
]{hyperref}

\allowdisplaybreaks[1]   
\usepackage[compact]{titlesec}
\titlespacing*{\section}{0pt}{4pt plus 2pt}{1pt plus 1pt}
\titlespacing*{\subsection}{0pt}{2pt plus 1pt}{1pt}
\titlespacing*{\subsubsection}{0pt}{1pt plus 1pt}{0pt plus 1pt}
\usepackage{placeins}
\usepackage{cite}
\usepackage{balance} 
\usepackage{scalefnt}

\newcommand{\blue}[1]{\textcolor{black}{#1}}

\begin{document}
\bstctlcite{IEEEexample:BSTcontrol}
\scalefont{0.97}

\title{Extended Object Sensing in Communication-Centric Bistatic ISAC Systems via Gaussian Processes}
\author{M. Ertug Pihtili,~\IEEEmembership{Graduate Student Member,~IEEE,}
        Ossi Kaltiokallio,~\IEEEmembership{Member,~IEEE,}
        Julia Equi,~\IEEEmembership{Member,~IEEE,}
        Roland Hostettler,~\IEEEmembership{Member,~IEEE,}
        Jukka Talvitie,~\IEEEmembership{Member,~IEEE,}
        Elena Simona Lohan,~\IEEEmembership{Senior Member,~IEEE,}\\
        Rui Dinis,~\IEEEmembership{Senior Member,~IEEE,}
        Ertugrul Basar,~\IEEEmembership{Fellow,~IEEE,}
        and Mikko Valkama,~\IEEEmembership{Fellow,~IEEE} \\ \vspace{-3mm}
\thanks{M. Ertug Pihtili, Ossi Kaltiokallio, Jukka Talvitie, Elena Simona Lohan, Ertugrul Basar, and Mikko Valkama are with Tampere University, Finland.}
\thanks{Julia Equi is with Ericsson Research, Finland.}
\thanks{Roland Hostettler is with Uppsala University, Sweden.}
\thanks{Rui Dinis is with Instituto de Telecomunicações, Portugal.}
} 

\markboth{}{}

\maketitle
\begin{abstract}
\textls[-6]{\blue{\Ac{isac} is envisioned to bring a paradigm shift by enabling intelligent future wireless networks through radio-based perception. As communication systems adopt larger bandwidths and massive antenna arrays to support emerging \acl{6G} use cases, high-resolution sensing capabilities are further enabled, allowing objects of interest to be resolved as multiple scattering points rather than a \acl{ps}. This motivates \emph{\ac{exo} models}, which enable inference of shape information to enhance environmental awareness. This paper proposes an \ac{exo} sensing framework for communication-centric \ac{isac} systems, where multiple scattering points distributed along the \ac{exo} contour are acquired through bistatic sensing using paired \acl{aoa}/delay estimates obtained from a tailored \acl{2d} unitary \acl{esprit} algorithm. Subsequently, a \acl{gp}-based \acl{ekf} framework is developed for joint \ac{exo} tracking and shape estimation, where the prior initialization challenge is addressed under partial contour visibility, while a measurement noise covariance approximation is obtained from the analytically derived \acl{fim}. The computational complexity of the main sensing and filtering components is further analyzed. Finally, an environment-aware communication scheme is devised to mitigate \acl{los} blockage between the \acl{bs} and the \acl{ue} by exploiting the estimated \ac{exo} parameters. Computer simulation results demonstrate that accurate shape estimation can be achieved within a bistatic \ac{isac} framework and that the inferred information can subsequently be exploited to improve communication reliability, with the proposed framework outperforming the baseline methods in most evaluated cases.}}
\end{abstract}

\acresetall
\section{Introduction}
\IEEEPARstart{T}{he} \textls[-6]{\ac{6G} wireless networks are anticipated to achieve environmental awareness through radio-based perception, as the convergence of sensing and communication in terms of hardware requirements and signal processing capabilities facilitates the use of sensing within the existing spectrum~\cite{Gonzalez2024}. These synergies enable integration and coordination gains, establishing \ac{isac} as a key technology for next-generation wireless communication systems~\cite{Cui2021}. As a result, \ac{isac} is expected to introduce a paradigm shift in wireless networks by leveraging sensing to enable a wide range of promising use cases, from environment monitoring to sensing-aided communication, as highlighted by the Third Generation Partnership Project (3GPP), which introduced 32 use cases in Release 19~\cite{3gpp22837} and further expanded them in the 6G Release 20~\cite{3gpp22870}, as well as by the European Telecommunications Standards Institute (ETSI), which has recently identified 18 advanced use cases~\cite{ETSI2025}.}\\
\textls[-8]{\indent In the context of \ac{isac}, sensing encompasses operations such as detection, tracking, and parameter estimation by analyzing variations in the backscattered radio signal and benefits from deterministic signaling (reference signals) for accurate detection and estimation, whereas communication relies on random signaling to maximize the data rate~\cite{Zhang2026}. Therefore, sensing and communication impose different waveform requirements, and accordingly, \ac{isac} can be classified into three categories depending on the employed waveform: joint design, sensing-centric design, and communication-centric design~\cite{Lui2022}. The \emph{joint design} aims to balance sensing and communication tasks through a scalable tradeoff, while \emph{sensing-centric design} employs sensing-optimized waveforms to ensure high sensing accuracy at the expense of reduced communication data rate~\cite{Cui2021}. In contrast, the \emph{communication-centric design} leverages communication waveforms such as \ac{ofdm} to perform both tasks simultaneously~\cite{Gonzalez2024}.}\\ 
\textls[-6]{\indent Although random communication signals degrade sensing performance, the inherent structure of \ac{ofdm} enables high-resolution delay and Doppler processing while maintaining reliable data transmission; therefore, considering the dense deployment of wireless communication infrastructure, communication-centric \ac{isac} has emerged as a promising paradigm for 6G networks~\cite{Dai2026}. To this end, to enable sensing through \ac{ofdm}, a \ac{dft}-based method was presented in~\cite{Xiao2024} to jointly estimate the \ac{aoa}, range, and Doppler shift using a constructed radar data cube. In~\cite{Chen2023}, the \ac{music} algorithm was employed to overcome the limited resolution of \ac{dft}-based approaches for parameter estimation, where the number of sources was determined by comparing the eigenvalues of the received signal correlation matrix with a predefined threshold, after which a \ac{kf}-based \ac{csi} enhancement method was proposed to improve communication performance. Furthermore, an algorithm based on \ac{esprit} was employed in~\cite{Xiang2023} to separately extract the range and velocity of a moving target in a monostatic \ac{isac} scenario.}\\
\textls[-6]{\indent Interestingly and importantly, the existing state-of-the-art predominantly relies on \emph{\ac{ps} models} for sensing and 
tracking applications in the context of \ac{isac} systems~\cite{Xiao2024, Chen2023, Shahmansoori2018, Xiang2023, Yang2025, Dai2026}, despite the fact that physical objects of interest possess \emph{spatial extent}. As wireless communication systems evolve toward higher frequencies and employ massive antenna arrays to meet the demands of next-generation systems, the delay and angle resolutions improve due to increased bandwidth and enlarged array aperture, respectively~\cite{Gonzalez2024}. Furthermore, \ac{ofdm} waveforms promote high-resolution sensing, particularly at \ac{mmWave} frequencies, also known as frequency range 2 (FR2), when combined with \ac{mimo} architectures~\cite{Dai2026}. Accordingly, the high-resolution capabilities of \ac{isac} systems motivate moving beyond \ac{ps} models toward \emph{\ac{exo} models}~\cite{Du2023}. Specifically, when passive objects are in close proximity, multiple reflection points can be resolved depending on the object size, enabling the \ac{isac} system to collect backscattered signals from multiple points on the same object and perform \ac{exo} sensing, thereby facilitating the inference of additional information, particularly the spatial extent or shape. Consequently, future perceptive networks can leverage shape information inferred through the sensing functionality of wireless communication infrastructure to unlock a wide range of advanced use cases, including enhanced sensing and environment-aware communication. This is also the main scope of this article.}\vspace{-0.5mm}\\
\textls[-6]{\indent The concept of \ac{exo} sensing has been studied for tracking applications, mostly \emph{outside the cellular/\ac{isac} context}, where the shape and kinematic parameters of an object are jointly estimated, typically from synthetically generated noisy measurements. The \ac{rhm} was introduced in~\cite{Baum2014}, where each measurement was assumed to originate from a randomly scaled version of the object boundary, modeled as a star-convex shape or an ellipse. For elliptical \acp{exo}, a closed-form solution was proposed in~\cite{Yang2019} to estimate the center position, orientation, and semi-axis lengths, in which the shape parameters were obtained through pseudo-measurements constructed from the actual measurements. In~\cite{Wahlstrom2015}, the object contour was represented as a radial function of the polar angle in the local coordinate frame, and \ac{gp}-based filtering was employed within an \ac{ekf} framework for joint recursive estimation of shape and kinematic parameters. Building upon this, a spatio-temporal \ac{gp} model was introduced in~\cite{Aftab2019} to handle irregular and non-rigid \acp{exo}, addressing limitations of conventional \ac{gp}-based methods.}\vspace{-0.5mm}\\ 
\textls[-2]{\indent In the \emph{context of \ac{isac}}, both \ac{ps} and \ac{exo} models were considered in~\cite{Liu2022} to optimize target estimation performance. For the \ac{ps} model, the beamforming design was optimized based on the \ac{crb} of the azimuth angle. For the \ac{exo} model, beamforming optimization in both single- and multi-user scenarios employed the \ac{crb} of the target response matrix, which characterizes a target surface composed of distributed \acp{ps}. In~\cite{Hua2024}, the \ac{crb}-rate tradeoff was investigated for both models. A sensing-aided communication scheme was proposed in~\cite{Du2023} to enable predictive beamforming for a vehicular \ac{ue}, with the vehicle modeled as an \ac{exo} to overcome the limitations of \ac{ps} models. The study emphasized that the beam should illuminate the entire vehicle to resolve as many scattering points as possible, thereby improving the center position estimate. Beam alignment in~\cite{Du2023} was achieved through an \ac{ekf} based on the estimated \ac{ue} location. In a cooperative \ac{isac} scenario involving an \ac{exo}, joint node selection and beamforming design were investigated in~\cite{Gu2026} to minimize the \ac{crb}. The results highlighted the need for wider beams than in \ac{ps}-based sensing and the applicability of \ac{exo} models when the object is sufficiently close to the sensing \ac{bs}. Moreover, a beamforming design based on error ellipses for \ac{exo} models was proposed in~\cite{Zhou2026} to improve communication performance. Beyond beamforming design, a \ac{gp}-based method was applied to real-world experimental data in~\cite{Ertug2026} to estimate the shapes of static objects in \ac{mmWave} \ac{slam} scenarios, showing that shape estimation performance varies with the object shape and the observed contour portion.}\\
\textls[-6]{\indent Finally, from the communication standpoint, \ac{isac} can improve communication \ac{qos} by leveraging the environmental awareness enabled by the sensing capabilities \cite{Lui2022}. In particular, at \ac{mmWave} frequencies, objects in the environment can obstruct the \ac{los} link, thereby degrading communication performance noticeably since \ac{mmWave} systems predominantly rely on \ac{los} propagation~\cite{Kutty2016}. In this context, the network can sense the surrounding environment and proactively mitigate potential blockage effects to maintain reliable communication~\cite{Gonzalez2024}. An alternative approach is to integrate radio-based sensing with cameras or other optical sensors within \ac{isac} systems to overcome the limitations of sensing-only environment-aware schemes. However, \ac{rf} sensing is inherently more robust to wireless medium impairments and offers significant advantages in cost and complexity compared to camera-based solutions, while sensor fusion further increases system complexity~\cite{Shi2026}.}\\
\textls[-6]{\blue{\indent In light of above, the present work aims to develop \ac{exo} sensing framework through the available wireless communication infrastructure to achieve environmental awareness, and exploits the inferred shape and kinematic information to support reliable communication. Existing \ac{exo} tracking and shape estimation methods~\cite{Baum2014, Wahlstrom2015, Yang2019, Aftab2019} do not model how measurements are obtained from radio signals, are mostly evaluated with measurements from the entire \ac{exo} contour, and typically assume a known measurement noise covariance matrix. In the context of \ac{isac}, prior works on \ac{exo} models mainly focus on beamforming design~\cite{Liu2022, Du2023, Gu2026, Zhou2026}, whereas joint inference of shape and kinematic parameters remains largely unexplored. To address these gaps, we propose a communication-centric bistatic \ac{isac} framework at \ac{mmWave} frequencies, with the following main contributions and novelty:}}
\textls[-6]{\blue{\begin{itemize}
\vspace{-0.1cm}
\item A communication-centric bistatic \ac{isac} framework is introduced for joint \ac{exo} shape and trajectory estimation from the contour portion visible to both the sensing \ac{tx} and \ac{rx}, via GP-based EKF formulation, moving beyond the conventional \ac{ps} assumption.
\item A complete bistatic sensing pipeline is developed for \ac{ofdm} systems with \acp{ula} and evaluated for rounded-rectangular, elliptical, and star-convex \ac{exo} shapes. It applies \ac{2d} spatial smoothing across \ac{rx} antennas and subcarriers to decorrelate coherent sources, after which the \acp{aoa} and delays of the detected scattering points are jointly estimated and paired through a tailored \ac{2d} unitary \ac{esprit} algorithm.
\item The measurement noise covariance in the \ac{gp}-based \ac{ekf} is approximated using the \ac{fim} of the scattering-point positions, and a prior initialization method is proposed to mitigate the initial-center bias caused by partial contour visibility. Furthermore, a computational complexity analysis quantifies how the cost scales with the number of resolved scattering points and the number of candidate \acp{ekf} used for prior selection.
\item An environment-aware communication scheme exploits the estimated \ac{exo} shape and kinematic parameters to predict \ac{los} blockage of the \ac{ue} link and guide handovers between \acp{bs}, improving communication reliability.
\vspace{-0.05cm}
\end{itemize}}}

\textls[-6]{The rest of the article is organized as follows. Section \ref{section_2} presents the system model, Section \ref{section_3} introduces the proposed \ac{exo} sensing framework, Section \ref{section_4} describes the proposed environment-aware communication scheme, Section \ref{section_5} presents and analyzes the numerical results, and Section \ref{section_6} concludes the paper. Selected derivations are reported in the Appendices \ref{app: A} and \ref{app: B}.}

\textls[-10]{\textit{Notation:} Scalars are denoted by italic letters, such as $x$, while vectors and matrices are represented by bold lowercase and bold uppercase letters, such as $\mbf{x}$ and $\mbf{X}$, respectively. The sets of real and complex numbers are denoted by $\mbb{R}$ and $\mbb{C}$, respectively. For a square matrix $\mbf{X}$, $\mbf{X} \succ \mbf{0}$ indicates that $\mbf{X}$ is positive definite. The notation $[\cdot]_{i:j}$ denotes the subvector or submatrix with indices from $i$ to $j$. Matrix transpose, Hermitian transpose, conjugate, and inverse are denoted by $(\cdot)^T$, $(\cdot)^H$, $(\cdot)^\ast$, and $(\cdot)^{-1}$, respectively, while $\lVert\cdot\rVert$ denotes the Euclidean norm, and $|\cdot|$ denotes the magnitude of a scalar and the determinant of a square matrix. The operator $\operatorname{diag}(\cdot)$ constructs a diagonal matrix from its scalar arguments or from the diagonal entries of a square-matrix argument, whereas $\operatorname{blkdiag}(\cdot)$ constructs a block-diagonal matrix, and $\operatorname{vec}(\cdot)$ stacks the columns of a matrix into a vector. The symbols $\otimes$ and $\odot$ denote the Kronecker and Hadamard products, respectively. $\mbf{I}_N$ denotes the $N\times N$ identity matrix, whereas $\mbf{0}_N$ and $\mbf{0}_{N\times M}$ denote the zero vector of dimension $N$ and the $N\times M$ zero matrix, respectively. The expectation, real part, and imaginary part are denoted by $\mbb{E}[\cdot]$, $\Re(\cdot)$, and $\Im(\cdot)$, and $p(\cdot)$ denotes a probability mass or density function. The Gaussian distribution with mean $\bs{\mu}$ and covariance matrix $\bs{\Sigma}$ is denoted by $\mathcal{N}(\bs{\mu},\bs{\Sigma})$, whereas $\mathcal{CN}(\bs{\mu},\bs{\Sigma})$ and $\mcl{U}(\cdot)$ denote the circularly symmetric complex Gaussian and uniform distributions. Finally, $\lceil\cdot\rceil$ denotes the ceiling function, $j=\sqrt{-1}$ denotes the imaginary unit, and $\arg(\cdot)$ and $\arg(\cdot,\cdot)$ represent the phase and the four-quadrant inverse tangent function, respectively.}

\section{System Model}
\label{section_2}
\begin{figure}[t]
    \centering
    \includegraphics[width=0.84\linewidth]{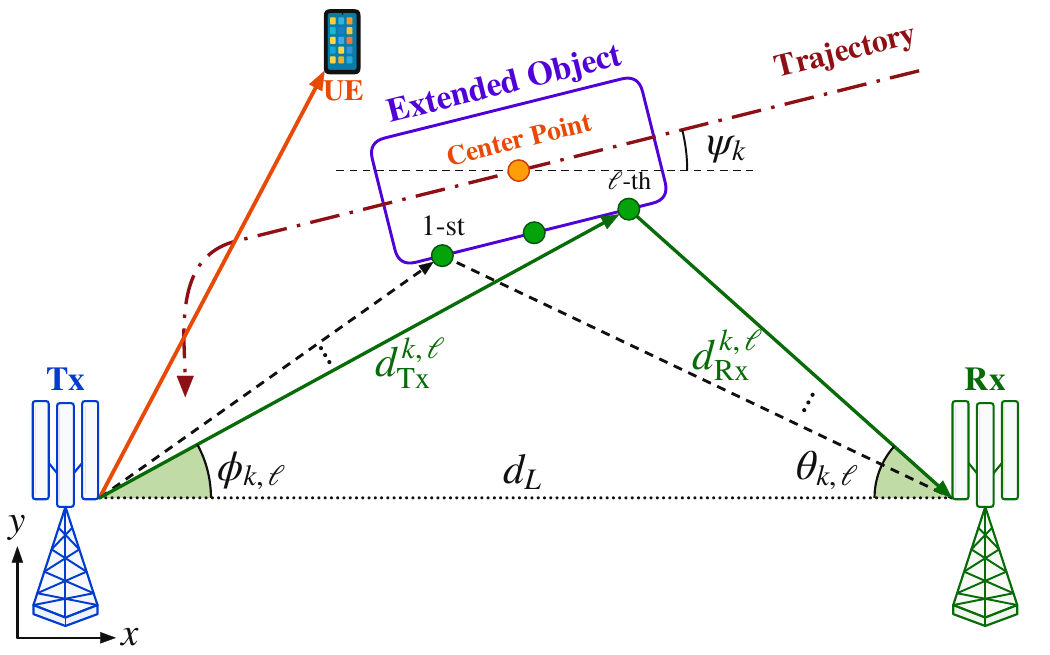}
    \vspace{-0.1cm}
    \caption{System model of the proposed communication-centric \ac{isac} framework, where bistatic \ac{bs}--\ac{bs} sensing provides measurements from the visible \ac{exo} contour for joint shape and trajectory estimation, which in turn enables environment-aware communication. \vspace{0.05cm}}
    \label{fig: SysMod}
\end{figure}

\textls[-6]{We consider a communication-centric \ac{isac} system built upon bistatic network-side (BS-BS) sensing, where \ac{bs}$_1$ serves as the sensing \ac{tx} located at $\mbf{p}_\tx = \vect{x_\tx, \; y_\tx}^T \in \mbb{R}^2$, and \ac{bs}$_2$ serves as the sensing \ac{rx} located at $\mbf{p}_\rx = \vect{x_\rx, \; y_\rx}^T \in \mbb{R}^2$, with known positions and orientations. The \ac{tx} and \ac{rx} are separated by the baseline distance $d_\mrm{L} = \lVert \mbf{p}_\rx - \mbf{p}_\tx \rVert$ and are equipped with dedicated \acp{ula} comprising $N_\tx$ and $N_\rx$ antennas for sensing, respectively, while $N_\bss$ antennas are employed for communication. All distances and position coordinates are expressed in meters (m), unless otherwise specified. As illustrated in \figref{fig: SysMod}, the dual-functional system leverages the existing wireless infrastructure to communicate with the \ac{ue} while performing bistatic sensing to collect measurements from the \ac{exo} contour at discrete time steps $k$ with sampling interval $\Delta_k$. These measurements enable \ac{exo} tracking and shape estimation, which in turn enhance communication performance through environmental awareness.}

\subsection{Extended Object and Measurement Generation}
\textls[-6]{In this work, a vehicle is modeled as an \ac{exo}, and measurements are collected along its contour $\mcl{C}$. Since the \ac{tx} employs analog beamforming with $N_\tx$ antennas steered toward the direction $\phi_s$, measurements can only be collected from the contour portion within the \ac{fov} jointly defined by the \ac{tx} beam and the \ac{rx} antenna array.\footnote{\textls[-5]{For simplicity, analog beamforming is assumed at the \ac{tx}, and \ac{rx} beamforming is omitted to facilitate the proposed estimator. The resulting interference from environmental objects is assumed to be separable in the angular and delay domains and thus effectively suppressed.}} Assuming that the \ac{exo} contour is represented by $n_{\mrm{ExO}}$ equally spaced points along a simple closed contour and ordered counterclockwise, the $e$-th contour point is denoted by $\mbf{v}_k^e = \vect{x_k^e,\;y_k^e}^T \in \mbb{R}^2$, where $e \in \{1,\ldots,n_{\mrm{ExO}}\}$. The visible portions of the contour for the \ac{tx} and \ac{rx} are then defined as $\mcl{C}_{\tx,k}^\mrm{FoV} = \{\mbf{v}_k^e \in \mcl{C}: (\mbf{v}_k^e-\mbf{p}_\tx)^T\mbf{o}(\mbf{v}_k^e)\leq0\}$ and $\mcl{C}_{\rx,k}^\mrm{FoV} = \{\mbf{v}_k^e \in \mcl{C}: (\mbf{v}_k^e-\mbf{p}_\rx)^T\mbf{o}(\mbf{v}_k^e)\leq0\}$, respectively, where $\mbf{o}(\mbf{v}_k^e)=[y_k^{e+1}-y_k^e,\;-(x_k^{e+1}-x_k^e)]^T/\lVert\mbf{v}_k^{e+1}-\mbf{v}_k^e\rVert$ is the outward unit normal of the segment connecting $\mbf{v}_k^e$ and $\mbf{v}_k^{e+1}$, used as the outward normal at $\mbf{v}_k^e$ with circular indexing, i.e., $\mbf{v}_k^{n_{\mrm{ExO}}+1}=\mbf{v}_k^1$. Considering the overlapping \ac{fov} region $\mcl{A}=\mcl{C}_{\tx,k}^\mrm{FoV}\cap\mcl{C}_{\rx,k}^\mrm{FoV}$, the contour points in $\mcl{A}$ are denoted by $\mbf{c}_{\Bar{n}_e}=\vect{c^x_{\Bar{n}_e},c^y_{\Bar{n}_e}}^T$, where $\Bar{n}_e$ indexes the points belonging to $\mcl{A}$. Finally, the set of contour points from which valid measurements can be collected, after accounting for the \ac{tx} beam, is defined as
\begin{equation}
\mcl{C}^\mrm{FoV}_k = \lc{\mbf{c}_{\Bar{n}_e}\in\mcl{A}:\left|\arg\!\lp{\chi_y, \chi_x} -\phi_s\right|\leq 0.5\,\phi^s_{3\mrm{dB}}},
\label{eq: C_LoS}
\end{equation}
where $\chi_x=c^x_{\Bar{n}_e}-x_\tx$, $\chi_y=c^y_{\Bar{n}_e}-y_\tx$, and $\phi^s_{3\mrm{dB}}=\frac{1.77}{N_\tx\cos(\phi_s)}$ determines the angular sector of the \ac{tx} beam from which measurements are collected.}

\subsection{Channel and Received Signal Model}
\textls[-8]{Building on \eqref{eq: C_LoS}, $L_k$ valid measurements are resolved along the \ac{exo} contour, where the position of the $\ell$-th measurement at time step $k$ is given by $\mbf{p}_\kl = \vect{x_\kl, \; y_\kl}^T \in \mbb{R}^2$, with $\ell \in \{1,\ldots,L_k\}$. The distances between the $\ell$-th point and the \ac{tx} and \ac{rx} are $\dtx = \lVert \mbf{p}_\tx - \mbf{p}_{k,\ell} \rVert$ and $\drx = \lVert \mbf{p}_\rx - \mbf{p}_{k,\ell} \rVert$, respectively, and the bistatic distance $\dbis = \drx + \dtx$ defines the \ac{tx}-\ac{exo}-\ac{rx} propagation path of the $\ell$-th measurement at time step $k$. Each measurement thus forms a bistatic triangle characterized by the \ac{aod} $\phi_\kl = \operatorname{arg}\lp{y_\kl - y_\tx, \; x_\kl - x_\tx}$, the \ac{aoa} $\theta_\kl = \operatorname{arg}\lp{y_\kl - y_\rx, \; x_\rx - x_\kl}$, and the distances $\drx$ and $\dtx$.}

\textls[-8]{To promote high-resolution sensing, the \ac{tx} operates at a \ac{mmWave} carrier frequency $f_\mrm{c} = c / \lambda_\mrm{c}$, where $\lambda_\mrm{c}$ denotes the wavelength and $c$ is the speed of light, and transmits an \ac{ofdm} waveform with bandwidth $BW$ across $N_a$ active subcarriers and $M_s$ \ac{ofdm} symbols. The sensing channel $\mbf{H}^k_{n,m} \in \mbb{C}^{N_\rx \times N_\tx}$ for the $n$-th subcarrier of the $m$-th \ac{ofdm} symbol is then given by~\cite{Gonzalez2024}}
\begin{equation}
    \mbf{H}^k_{n,m}  = \sum_{\ell = 1}^{L_k}\beta_\kl e^{-j2\pi n\Delta_f \tau_\kl} e^{j2\pi mT_sf_{\mrm{D}_\kl}} \mbf{a}_\rx(\theta_\kl)\mbf{a}_\tx^H(\phi_\kl),
\label{eq: H}
\end{equation}
\textls[-6]{where $\beta_\kl$ is the pathloss-included \ac{rcs} following the Swerling-I model, i.e., $\beta_\kl \sim \mcl{CN}(0, \delta_\kl\sigma^2_\mrm{RCS})$, with $\delta_\kl = \frac{\mrm{G}_\tx \mrm{G}_\rx \lambda_\mrm{c}^2}{(4\pi)^3 (d_\tx^{\kl} d_\rx^{\kl})^2}$ denoting the free-space path loss, where $\mrm{G}_\tx$ and $\mrm{G}_\rx$ are the \ac{tx} and \ac{rx} antenna gains, respectively. Moreover, $\tau_\kl = \dbis/c$ represents the delay, $f_{\mrm{D}_\kl}$ is the Doppler shift of the $\ell$-th measurement at time step $k$, $\Delta_f$ is the subcarrier spacing, $T_\mrm{s} = (1/\Delta_f) + T_\mrm{CP}$ is the effective \ac{ofdm} symbol duration with $T_\mrm{CP}$ denoting the \ac{cp} duration, and $\mbf{a}_\rx(\theta_\kl) = e^{j \pi \sin \theta_\kl \mbf{n}_\rx} \in \mbb{C}^{N_\rx \times 1}$ is the receive array steering vector, where $\mbf{n}_\rx = \vect{0, \cdots, N_\rx-1}^T$, while the transmit array steering vector can be derived analogously. Therein, to ensure orthogonality between subcarriers in the presence of Doppler effects, the maximum Doppler shift $f^{\mrm{D,max}}_{k,\ell}$ must satisfy $f^{\mrm{D,max}}_{k,\ell} \ll \Delta_f$. Furthermore, to prevent \ac{isi}, the \ac{cp} duration must satisfy $T_\mrm{CP} > \tau_{k,\ell}$ for sensing.}

\textls[-6]{Upon receiving the backscattered signal from the \ac{exo}, the \ac{rx} obtains the position of the $\ell$-th point (measurement) at time step $k$ by solving the bistatic triangle using the \acp{aoa} and delays inferred from the received sensing signal, which is given by \begin{equation} 
    \mbf{y}^{s,k}_{n,m} = \mbf{H}^k_{n,m}\mbf{f}^s_\tx x_{n,m}^k + \mbf{w}^{s,k}_{n,m}, 
\end{equation} 
\blue{where $\mbf{f}^s_\tx = \sqrt{{P_s}/{N_\tx}}\,\mbf{a}_\tx(\phi_s) \in \mbb{C}^{N_\tx \times 1}$ is the analog precoding or beamforming vector, with $P_s$ denoting the transmit power allocated to the sensing beam.} Moreover, $x_{n,m}^k \in \mcl{M}$ is a random communication symbol drawn from an $M$-ary \ac{qam} alphabet $\mathcal{M}$, and $\mbf{w}^{s,k}_{n,m} \in \mbb{C}^{N_\rx}$ is the \ac{awgn} vector whose entries follow $w^{s,k}_{n,m} \sim \mcl{CN}(0, \sigma^2_{w_s})$. Assuming that the \ac{tx} and \ac{rx} share knowledge of all transmitted symbols, the channel can be estimated through reciprocal filtering by performing element-wise division of $\mbf{y}^{s,k}_{n,m}$ by the known symbols $x^k_{n,m}$~\cite{Colone2022}. Hence, the estimated channel, whose parameters are subsequently used for \ac{exo} tracking and shape estimation, is expressed as
\begin{align} 
    \mbf{\widetilde{h}}^k_{n,m}  &= \sum_{\ell = 1}^{L_k}\beta_\kl e^{-j2\pi n\Delta_f \tau_\kl} e^{j2\pi mT_s f_{\mrm{D}_\kl}} \nonumber\\ &\times\mbf{a}_\rx(\theta_\kl)\mbf{a}_\tx^H(\phi_\kl)\mbf{f}^s_\tx + \mbf{\widetilde{w}}^{s,k}_{n,m}, \label{eq: H_est} 
\end{align} 
and where $\mbf{\widetilde{w}}^{s,k}_{n,m} = \mbf{w}^{s,k}_{n,m}/x^k_{n,m} \sim \mcl{CN}(0, \widetilde{\sigma}^2_{w_s}\mbf{I}_{N_\rx})$.}
\vspace{0.05cm}
\section{Extended Object Sensing}
\vspace{-0.0cm}
\label{section_3}
\textls[-6]{In this work, \ac{exo} sensing refers to collecting valid measurements from the illuminated contour $\mcl{C}_k^\mrm{FoV}$ of the object and estimating their positions in Euclidean space using a bistatic sensing setup that leverages the existing communication infrastructure. These position estimates are subsequently used as measurements in a \ac{gp}-based \ac{ekf} for joint shape and trajectory estimation of the \ac{exo}.}
\vspace{-0mm}
\subsection{Joint \ac{aoa}/Delay Estimation}
\textls[-6]{The objective is to first detect the number of scatterers originating from the contour of the \ac{exo}, and then estimate the \ac{aoa} and delay to determine the position of each point in \ac{2d} space. Since the \ac{exo} is likely to generate multiple measurements per scan, the estimated \acp{aoa} and delays must be associated to determine the position of each measurement. To this end, the \ac{2d} unitary \ac{esprit} algorithm, tailored for \ac{ofdm} transmission with a \ac{ula}, can be employed to obtain joint \ac{aoa}/delay estimates, thereby inherently associating each pair. Specifically, a matrix $\mbf{\widetilde{H}}^k_{m} = \vect{\mbf{\widetilde{h}}^k_{0,m}, \ldots, \mbf{\widetilde{h}}^k_{N_a-1,m}} \in \mbb{C}^{N_\rx \times N_a}$ is defined by gathering all subcarriers of the $m$-th \ac{ofdm} symbol for sensing. However, $\mbf{\widetilde{H}}^k_{m}$ contains coherent sources, which prevents the estimation of all $L_k$ \ac{aoa}/delay pairs at time step $k$, since this can be considered a multiple-source sensing problem requiring decorrelated sources. Consequently, spatial smoothing is applied to obtain decorrelated sources. To do so, $\mbf{\widetilde{H}}^k_{m}$ is divided into submatrices through a smoothing window whose size is $N_\rx^{\mrm{sub}} \times N_a^{\mrm{sub}}$, and the corresponding total number of snapshots is
$N_{\text{snap}} = (N_\rx - N_\rx^{\mrm{sub}} + 1) \times (N_a - N_a^{\mrm{sub}} + 1).$ For each snapshot, a pair of starting indices $(r, s)$ is considered, where $r \in \{1,\dots,N_\rx-N_\rx^{\mrm{sub}}+1\}$ and $s \in \{1,\dots,N_a-N_a^{\mrm{sub}}+1\}$. Subsequently, a submatrix $\bs{\Xi}_{m}^{k} \in \mbb{C}^{N_\rx^{\mrm{sub}} \times 
N_a^{\mrm{sub}}}$ of $\mbf{\widetilde{H}}^k_{m}$ is constructed as~\cite{Yamada1991}
\begin{equation}
\lb{\bs{\Xi}_{m}^{k}}_{r,s} =
\lc{\mbf{\widetilde{H}}^k_{m}(\iota,\zeta)}_{%
\substack{\iota = r,\dots,r + N_\rx^{\mrm{sub}} - 1 \\ \zeta = s,\dots,s + N_a^{\mrm{sub}} - 1 } },
\end{equation}
where $\iota$ and $\zeta$ denote the row and column indices, respectively. Each submatrix is then vectorized and averaged over $m$ to form $\tilde{\mbf{h}}_{(r,s)}^k \in \mbb{C}^{N_\rx^{\mrm{sub}}N_a^{\mrm{sub}} \times 1}$, given by
\begin{equation}
\tilde{\mbf{h}}_{(r,s)}^k = \frac{1}{M_s}\sum_{m=0}^{M_s - 1}\operatorname{vec}\lp{\lb{\bs{\Xi}_{m}^{k}}_{r,s}}.
\end{equation}}
\indent Finally, the observation matrix is constructed by concatenating all column vectors to obtain the smoothed channel matrix $\mbf{\widetilde{H}}^k_{\text{smth}} \in \mbb{C}^{N_\rx^{\mrm{sub}} N_a^{\mrm{sub}} \times N_{\text{snap}}}$, expressed as
\begin{equation}
\mbf{\widetilde{H}}^k_{\text{smth}} =
\vect{\tilde{\mbf{h}}_{(r,s)}^k,\; \dots,\; \tilde{\mbf{h}}_{(N_\rx-N_\rx^{\mrm{sub}}+1,\;N_a-N_a^{\mrm{sub}}+1)}^k}.
\end{equation}
\indent The resulting $\mbf{\widetilde{H}}^k_{\text{smth}}$ decorrelates the coherent scattering components, enabling \ac{exo} sensing through measurements originating from $\mcl{C}_k^\mrm{FoV}$. To initialize \ac{exo} sensing using the tailored algorithm, a transformation operator $\mathcal{T}(\cdot)$ is first defined, which maps the smoothed complex sensing matrix $\mbf{\widetilde{H}}^k_{\text{smth}} \in \mbb{C}^{N_\rx^{\mrm{sub}} N_a^{\mrm{sub}} \times N_{\text{snap}}}$ to a real-valued one $\mathcal{T}(\mbf{\widetilde{H}}^k_{\text{smth}}) \in \mbb{R}^{N_\rx^{\mrm{sub}} N_a^{\mrm{sub}} \times 2 N_{\text{snap}}}$, given by~\cite{Haardt1995-1}
\begin{equation}
\mathcal{T}(\mbf{\widetilde{H}}^k_{\text{smth}}) = \mbf{Q}_\Omega^{H}
\begin{bmatrix}
\mbf{\widetilde{H}}^k_{\text{smth}}, \, \bs{\Pi}_\Omega\lp{\mbf{\widetilde{H}}^{k}_{\text{smth}}}^{\ast}\! \bs{\Pi}_{N_{\text{snap}}}
\end{bmatrix}\mbf{Q}_{2N_{\text{snap}}},
\end{equation}
where $\Omega = N_\rx^{\mrm{sub}} N_a^{\mrm{sub}}$, 
$\bs{\Pi}_l \in \mbb{R}^{l \times l}$ is an exchange matrix that reverses the order of elements, and 
$\mbf{Q}_{2l+1} \in \mbb{C}^{(2l+1) \times (2l+1)}$ is expressed as~\cite{Haardt1995-1}
$\mbf{Q}_{2l+1} = \frac{1}{\sqrt{2}}
\left[\begin{smallmatrix}
\mbf{I}_l & \mbf{0} & j\mbf{I}_l\\
\mbf{0}^T & \sqrt{2} & \mbf{0}^T\\
\bs{\Pi}_l & \mbf{0} & -j\bs{\Pi}_l
\end{smallmatrix}\right]$, while $\mbf{Q}_{2l}$ is obtained by removing the center row and column of $\mbf{Q}_{2l+1}$.
Herein, the \ac{esprit} algorithm requires obtaining the signal subspace, which can be achieved by computing the \ac{svd} of $\mathcal{T}(\mbf{\widetilde{H}}^k_{\text{smth}})$, yielding
\begin{equation}
\mathcal{T}(\mbf{\widetilde{H}}^k_{\text{smth}}) = 
\begin{bmatrix}
\mbf{U}_{s} & \mbf{U}_{z}
\end{bmatrix}
\begin{bmatrix}
\bs{\Sigma}_{s} & \mbf{0} \\
\mbf{0} & \bs{\Sigma}_{z}
\end{bmatrix}
\begin{bmatrix}
\mbf{V}_{s}^{H} \\
\mbf{V}_{z}^{H}
\end{bmatrix},
\label{eq:svd}
\end{equation}
\textls[-6]{where $\bs{\Sigma}_{s}$ contains the $\hat{L}_k$ dominant singular values, and the unitary matrices $\mbf{U}$ and $\mbf{V}$ are partitioned accordingly. The $\hat{L}_k$ dominant left singular vectors, denoted by $\mbf{U}_s$, span the signal subspace. The number of dominant singular values, $\hat{L}_k$, is first determined using the \ac{mdl} criterion~\cite{Wax1985}. Subsequently, the signal subspace is constructed based on the estimated number of measurements $\hat{L}_k$, and the \ac{2d} unitary \ac{esprit} algorithm is applied to $\mbf{U}_s$ to estimate the corresponding \ac{aoa}/delay pairs. In this sense, the \ac{esprit} algorithm relies on the rotational invariance present in the signal subspace $\mbf{U}_{s}$, which is induced by the translational invariance in both the spatial and subcarrier domains. Furthermore, its unitary formulation reduces computational complexity by converting the complex-valued procedure into an equivalent real-valued one~\cite{Haardt1995-1}. To perform \ac{2d} unitary \ac{esprit} on the \ac{ofdm} transmission with a \ac{ula}, the selection matrices $\mbf{S}_1$ and $\mbf{S}_2$ for the spatial domain, and $\mbf{K}_1$ and $\mbf{K}_2$ for the subcarrier domain, must be constructed. These matrices divide each domain into two subdomains by exploiting the translational invariance property. The selection matrices for the spatial domain are}
\begin{subequations} 
    \begin{align}
        \mbf{S}_1 &= \mbf{Q}_{m_x}^H (\mbf{J}_{N_\rx} + \mbf{\Pi}_{m_x}\mbf{J}_{N_\rx}\mbf{\Pi}_{\Omega}) \mbf{Q}_\Omega, \\
        \mbf{S}_2 &= \mbf{Q}_{m_x}^H \mrm{j}(\mbf{J}_{N_\rx} - \mbf{\Pi}_{m_x}\mbf{J}_{N_\rx}\mbf{\Pi}_{\Omega}) \mbf{Q}_\Omega,
    \end{align}
\end{subequations}
where $m_x \!=\! N_a^\mrm{sub}\left(N_\rx^{\mrm{sub}} - 1\right)$, and $\mbf{J}_{N_\rx} = \mbf{I}_{N_a^\mrm{sub}} \otimes [\mbf{I}_{N_\rx^{\mrm{sub}}-1}\,\, \mbf{0}_{N_\rx^{\mrm{sub}}-1}]$. Furthermore, the selection matrices for the subcarrier domain are
\begin{subequations}
    \begin{align}
        \mbf{K}_1 &= \mbf{Q}_{m_y}^H (\mbf{J}_{N_a} + \mbf{\Pi}_{m_y}\mbf{J}_{N_a}\mbf{\Pi}_{\Omega}) \mbf{Q}_\Omega, \\
        \mbf{K}_2 &= \mbf{Q}_{m_y}^H \mrm{j}(\mbf{J}_{N_a} - \mbf{\Pi}_{m_y}\mbf{J}_{N_a}\mbf{\Pi}_{\Omega}) \mbf{Q}_\Omega,
    \end{align}
\end{subequations}
where $m_y \!=\! N_\rx^{\mrm{sub}}\left(N_a^\mrm{sub} - 1\right)$, and $\mbf{J}_{N_a} = [\mbf{I}_{N_a^\mrm{sub}-1}\,\, \mbf{0}_{N_a^\mrm{sub}-1}] \otimes \mbf{I}_{N_\rx^{\mrm{sub}}}$. By following the definition of the selection matrices, two equations for estimating the \ac{aoa} and delay through the tailored algorithm can be expressed as~\cite{Haardt1995-2}
\begin{equation}
\underbrace{\mbf{S}_1\mbf{U}_s}_{=\;\mbf{T}_{\mrm{S}_1}}
\mbf{\Upsilon}\!_{N_\rx}
\approx
\underbrace{\mbf{S}_2\mbf{U}_s}_{=\;\mbf{T}_{\mrm{S}_2}},
\qquad
\underbrace{\mbf{K}_1\mbf{U}_s}_{=\;\mbf{T}_{\mrm{K}_1}}
\mbf{\Upsilon}\!_{N_a}
\approx
\underbrace{\mbf{K}_2\mbf{U}_s}_{=\;\mbf{T}_{\mrm{K}_2}}.
\label{eq: K_Nr_K_K}
\end{equation}
Therein, \eqref{eq: K_Nr_K_K} can be solved using \ac{tls} to obtain $\mbf{\Upsilon}\!_{N_\rx}$ and $\mbf{\Upsilon}\!_{N_a}$~\cite{Haardt1995-1}. To this end, consider the \ac{evd} $\vect{\mbf{T}_{t_1},\;\mbf{T}_{t_2}}^{H}\vect{\mbf{T}_{t_1},\;\mbf{T}_{t_2}}=\mbf{E}_t\bs{\Lambda}_t\mbf{E}_t^{-1}$, where $\bs{\Lambda}_t$ contains the eigenvalues in descending order and $\mbf{E}_t$ contains the corresponding eigenvectors. The eigenvector matrix is partitioned into $\hat{L}_k\times\hat{L}_k$ blocks as $\mbf{E}_t=\left[\begin{smallmatrix}\mbf{E}_{11}^{t}&\mbf{E}_{12}^{t}\\ \mbf{E}_{21}^{t}&\mbf{E}_{22}^{t}\end{smallmatrix}\right]$, with $t\in\{\mrm{S},\mrm{K}\}$. Accordingly, the \ac{tls} solutions in the spatial and subcarrier domains are $\mbf{\Upsilon}\!_{N_\rx}^{\mrm{TLS}}=-\mbf{E}_{12}^{\mrm{S}}\big(\mbf{E}_{22}^{\mrm{S}}\big)^{-1}$ and $\mbf{\Upsilon}\!_{N_a}^{\mrm{TLS}}=-\mbf{E}_{12}^{\mrm{K}}\big(\mbf{E}_{22}^{\mrm{K}}\big)^{-1}$, respectively. Their complex combination is then formed to extract the eigenvalues corresponding to the \ac{aoa}/delay pairs:
\begin{equation}
    \mbf{\Upsilon}\!_{N_\rx}^\mrm{TLS} + j\mbf{\Upsilon}\!_{N_a}^\mrm{TLS}
    =
    \mbf{T}\,\mrm{diag}\!\left(\lambda_{k,1}, \dots, \lambda_{k,\hat{L}_k}\right)\mbf{T}^{-1},
    \label{eq: AoA_Rng}
\end{equation}
\textls[-6]{\blue{where $\lambda_\kl = \lambda_{\theta_\kl} + j\lambda_{\tau_\kl}$ denotes the $\ell$-th eigenvalue, whose real and imaginary parts correspond to the \ac{aoa} $\theta_\kl$ and delay $\tau_\kl$, respectively. Since both matrices share the eigenvector matrix $\mbf{T}$, each eigenvalue $\lambda_\kl$  provides jointly the \ac{aoa} and delay of the same scattering point, which yields automatic pairing~\cite{Haardt1995-2}.}} Accordingly, the estimated \ac{aoa}/delay pairs are expressed as
\begin{equation}
    \hat{\theta}_\kl = \sin^{-1}\!\left(\frac{\arg\!\left(\Gamma(\lambda_{\theta_\kl})\right)}{\pi}\right), \quad
    \hat{\tau}_\kl = -\frac{\arg\!\left(\Gamma(\lambda_{\tau_\kl})\right)}{2\pi \Delta_f}, \label{eq: AoA_D_Ests}
\end{equation}
where $\Gamma(x) = -(x - j)/(x + j)$. \\
\indent Given the estimated $\hat{\theta}_\kl/\hat{\tau}_\kl$ pairs in \eqref{eq: AoA_D_Ests}, the position of the $\ell$-th resolved contour point of the \ac{exo} in Euclidean space at time step $k$ is given by 
\begin{equation} 
\hat{\mbf{p}}_\kl = \begin{bmatrix} x_\mrm{Rx} - \hat{d}_\rx^{k,\ell}\cos{\hat{\theta}_\kl},\,\,\, y_\mrm{Rx} + \hat{d}_\rx^{k,\ell}\sin{\hat{\theta}_\kl} \end{bmatrix}^T, 
\end{equation} 
where $\hat{d}_\rx^{k,\ell} = \big(\hat{d}_{k,\ell}^{\,2} - d^2_\mrm{L}\big) / \big(2\lp{\hat{d}_{k,\ell} - d_\mrm{L}\cos{\hat{\theta}_\kl}}\big)$ with $\hat{d}_{k,\ell} = c\,\hat{\tau}_\kl$.
\subsection{Shape and Trajectory Estimation}
\subsubsection{GP-Based Recursive Shape Estimation \vspace{-0.1cm}} 
\textls[-6]{An \ac{exo} is characterized by its center point $\mbf{c}_k = \vect{x_k^c, \; y_k^c}^T \in \mbb{R}^2$ and its spatial extent $\mcl{C}$, along which measurements are collected. Each measurement point $\mbf{p}_\kl$ in \ac{2d} Euclidean space can be represented by a vector originating from $\mbf{c}_k$, and its estimate $\hat{\mbf{p}}_\kl$ in the global coordinate frame can be decomposed into the center point and a radial vector pointing from $\mbf{c}_k$ to the $\ell$-th measurement at time step $k$, facilitating joint shape estimation and center tracking as follows:
\begin{equation} 
\hat{\mbf{p}}_\kl = \mbf{c}_k + r_\kl \begin{bmatrix} \cos\vartheta_\kl\\ \sin\vartheta_\kl \end{bmatrix} + \mbf{n}_\kl, \label{eq: Meas_eq} 
\end{equation} where $\mbf{n}_\kl \sim \mcl{N}\lp{0, \mbf{R}_\kl}$ and $\mbf{R}_\kl$ is the measurement noise covariance matrix. Additionally, in \eqref{eq: Meas_eq}, $r_\kl$ denotes the radial distance from the \ac{exo} center point $\mbf{c}_k$ to the measurement $\hat{\mbf{p}}_\kl$, while the polar angle $\vartheta_\kl \in \lb{-\pi, \pi}$ represents the angular location of the measurement around $\mbf{c}_k$. Using the available measurements, tracking the \ac{exo} corresponds to tracking its center point $\mbf{c}_k$, and knowledge of $\mbf{c}_k$ facilitates shape estimation and vice versa. Consequently, center point tracking and shape estimation are inherently coupled, since $r_\kl$ and $\vartheta_\kl$ are both functions of $\mbf{c}_k$ and $\hat{\mbf{p}}_\kl$, implying that $\mbf{c}_k$ and the shape parameters $r_\kl$ and $\vartheta_\kl$ are interdependent.}\\
\textls[-6]{\indent In this context, as valid measurements along the contour $\mcl{C}_k^\mrm{FoV}$ become available over time, the shape of the \ac{exo} is estimated using \ac{rgp}, thereby enabling online estimation, whereas conventional \ac{gp} regression is inherently a batch process. To this end, a radial function $\mbf{r}_k = f\lp{\bs{\vartheta}_k}$ is defined to map the polar angles $\bs{\vartheta}_k = \vect{\vartheta_{k,1}, \cdots, \vartheta_{k,\hat{L}_k}}^T$ to the radial distances $\mbf{r}_k = \vect{r_{k,1}, \cdots, r_{k,\hat{L}_k}}^T$ at time step $k$. The radial function $f\lp{\bs{\vartheta}_k}$ is modeled as a \ac{gp}, expressed as~\cite{Rasmussen2008}
\begin{equation}
f\lp{\bs{\vartheta}_k} \sim \mcl{GP}\lp{\mbf{m}\lp{\bs{\vartheta}_k}, \mbf{C}\lp{\bs{\vartheta}_k, \bs{\vartheta}_k^\prime}},
\end{equation}
which induces a multivariate Gaussian distribution and is completely characterized by its mean function $\mbf{m}\lp{\bs{\vartheta}_k}$ and covariance function (kernel) $\mbf{C}\lp{\bs{\vartheta}_k, \bs{\vartheta}_k^\prime}$. To capture the \ac{2d} shape of the \ac{exo}, the \ac{pse} covariance function is employed~\cite{Rasmussen2008}. Its periodicity is determined by $\omega = 2\pi/\omega_\mrm{per}$, where $\omega_\mrm{per}$ denotes the period of the function. The covariance function, evaluated pairwise to form the covariance matrix for vector inputs, is given by
\begin{equation}
\mbf{C}\lp{\vartheta, \vartheta^\prime} = \sigma\!_f^2\exp\lp{-\frac{2\sin^2\lp{0.5\,\omega\lp{\vartheta - \vartheta^\prime}}}{\varepsilon^2}},
\label{eq: PSE}
\end{equation}
which is governed by two hyperparameters, $\sigma\!_f$ and $\varepsilon$, affecting the shape estimation performance. The signal variance $\sigma\!_f^2$ controls the amplitude of the function, while the length-scale $\varepsilon$ determines how quickly the function varies with the input.\\
\indent The aim of the \ac{gp} is to learn the radial function values $f\lp{\bs{\vartheta}_k}$ for the training inputs $\bs{\vartheta}_k$ through the bistatic measurements $\hat{\mbf{p}}_\kl$, and to make predictions for latent (unknown) function values $f\lp{\bs{\vartheta}_\ast} = \mbf{f}_\ast = \vect{f(\vartheta_\ast^1), \cdots, f(\vartheta_\ast^D)}^T \in \mbb{R}^{D}$ with known test inputs $\bs{\vartheta}_\ast$. Herein, the test inputs $\bs{\vartheta}_\ast$ are independent of the time index $k$ and remain fixed across all time steps. Furthermore, considering that $\mbf{f}_\ast$ serves as a sufficient statistic in the \ac{gp} state representation, such that the current measurements are conditionally independent of past measurements given $\mbf{f}_\ast$, the prior distribution $p(\mbf{f}_\ast \!\mid\! \mbf{r}_{1:k-1})$ is combined with the measurement likelihood $p(\mbf{r}_k \!\mid\! \mbf{f}_\ast)$ to obtain the posterior distribution
$p(\mbf{f}_\ast \!\mid\! \mbf{r}_{1:k}) \propto p(\mbf{r}_k \!\mid\! \mbf{f}_\ast)\, p(\mbf{f}_\ast \!\mid\! \mbf{r}_{1:k-1}),$ so as to enable shape estimation. As $r_{k,\ell}$ and $\mbf{f}_\ast$ are jointly Gaussian, the likelihood of each observation is $p(r_{k,\ell} \!\mid\! \mbf{f}_\ast) = 
\mcl{N}(\mbf{a}_{k,\ell}^\mrm{GP}\mbf{f}_\ast,\; \mbf{R}_{k,\ell}^\mrm{GP})$, whose mean and covariance, obtained by omitting the noise term in \eqref{eq: Meas_eq}, are given by~\cite{Huber2013}}
\begin{subequations}
\begin{align}
 \mbf{a}^\mrm{GP}_{k,\ell} \;=\; & \mbf{C}\lp{\vartheta_{k,\ell}, \bs{\vartheta}_\ast}\mbf{C}_\ast^{-1}, \label{eq: GP_A}\\
 \mbf{R}\!^\mrm{GP}_{k,\ell} \;=\; & \mbf{C}\lp{\vartheta_{k,\ell}, \vartheta_{k,\ell}} - \mbf{C}\lp{\vartheta_{k,\ell}, \bs{\vartheta}_\ast}\mbf{C}_\ast^{-1}\mbf{C}\lp{\vartheta_{k,\ell}, \bs{\vartheta}_\ast}^T, \label{eq: GP_R} 
\end{align}
\end{subequations}
\textls[-6]{where $\mbf{C}_\ast = \mbf{C}\lp{\bs{\vartheta}_\ast, \bs{\vartheta}_\ast}$. With fixed \ac{gp} hyperparameters, \eqref{eq: GP_A} and \eqref{eq: GP_R} depend only on the current input $\vartheta_{k,\ell}$ and the fixed test inputs $\bs{\vartheta}_\ast$, allowing observations to be processed recursively. This scalar formulation treats the center position and the input angles as known, and their estimation is addressed by the \ac{gp}-based \ac{ekf} in the following subsection.}\\
\textls[-12]{\indent Given that \ac{rgp} relies on time-series data, the state vector for shape estimation evolves as $\mbf{x}_{k}^\mrm{GP} = \mbf{F}^\mrm{GP}_{k-1}\mbf{x}^\mrm{GP}_{k-1} + \mbf{q}^\mrm{GP}_{k-1}$, where $\mbf{q}_{k-1}^\mrm{GP} \sim \mcl{N}(\mbf{0}, \mbf{Q}^\mrm{GP}_{k-1})$. Since the \ac{exo} contour is rigid, the state transition matrix and the process noise covariance are set to $\mbf{F}_{k-1}^\mrm{GP} = \mbf{I}_D$ and $\mbf{Q}^\mrm{GP}_{k-1} = \mbf{0}_{D\times D}$, respectively, such that $\mbf{x}_{k}^\mrm{GP} = \mbf{x}_{k-1}^\mrm{GP} = \mbf{f}_\ast$. To facilitate shape estimation through \ac{rgp}, the recursion starts from the initial prior $p(\mbf{f}_\ast) = \mathcal{N}(\mbf{0}, \; \mbf{C}_\ast)$. As measurements are collected at each time step $k$ from $\mcl{C}_k^\mrm{FoV}$, the prior is combined with the measurement likelihood to obtain the posterior distribution of $\mbf{x}_k^\mrm{GP}$. The recursion is then implemented using a \ac{kf}~\cite{Sarkka2013}, and the updated mean and covariance at time step $k$ are given by}
\begin{subequations}
\begin{align}
\overline{\mbf{m}}_k =& \overline{\mbf{m}}_k^- + \overline{\mbf{P}}_k^{-} \mbf{a}_{k,\ell}^{\mrm{GP}^T}\lb{\mbf{a}_{k,\ell}^\mrm{GP} \overline{\mbf{P}}_k^{-} \mbf{a}_{k,\ell}^{\mrm{GP}^T} + \mbf{R}_{k,\ell}^\mrm{GP}}^{-1}\nonumber\\
&\times \lp{r_{k,\ell} - \mbf{a}_{k,\ell}^{\mrm{GP}} \overline{\mbf{m}}_k^-}, \label{eq: Pred_Mean}
\end{align}
\begin{align}
\overline{\mbf{P}}_k = \overline{\mbf{P}}_k^{-} - \overline{\mbf{P}}_k^{-} \mbf{a}_{k,\ell}^{\mrm{GP}^T}\lb{\mbf{a}_{k,\ell}^\mrm{GP} \overline{\mbf{P}}_k^{-} \mbf{a}_{k,\ell}^{\mrm{GP}^T} + \mbf{R}_{k,\ell}^\mrm{GP}}^{-1}\mbf{a}_{k,\ell}^\mrm{GP}\overline{\mbf{P}}_k^{-}, \label{eq: Pred_Cov}
\end{align}
\end{subequations}
where $p(\mbf{f}_\ast \!\mid\! \mbf{r}_{1:k-1}) = \mcl{N}(\overline{\mbf{m}}_k^-, \overline{\mbf{P}}_k^{-})$ is the prior at time step $k$, i.e., the posterior from time $k-1$, \eqref{eq: Pred_Mean} represents the updated shape estimate, and \eqref{eq: Pred_Cov} captures the associated estimation uncertainty. The updates are applied sequentially for $\ell = 1, \ldots, \hat{L}_k$, where each update uses the posterior of the previous update as its prior.
\subsubsection{Joint \ac{exo} State and Shape Estimation with \ac{gp}}
\textls[-6]{Accurate shape estimation of the \ac{exo} contour using \ac{rgp} requires simultaneous tracking of the center position and heading angle. To this end, rearranging \eqref{eq: Meas_eq} using the bistatic position estimates originating from $\mcl{C}_k^\mrm{FoV}$ as measurements for \ac{exo} shape and trajectory estimation yields
\begin{equation}
    \hat{\mbf{p}}_{k,\ell} - \mbf{c}_k =  \mbf{u}_{k,\ell} f\lp{\vartheta_{k,\ell}}  + \mbf{n}_{k,\ell},
    \label{eq: Meas_eq2}
\end{equation}
where $\mbf{u}_{k,\ell}$ is the unit direction vector defined as $\mbf{u}_{k,\ell} = \frac{\hat{\mbf{p}}_{k,\ell} - \mbf{c}_k}{\lVert \hat{\mbf{p}}_{k,\ell} - \mbf{c}_k \rVert}$, and the polar angle $\vartheta_{k,\ell}$ in the global coordinate frame is given by $\vartheta_{k,\ell} = \operatorname{arg}(u_{k,\ell}^y, u_{k,\ell}^x)$. Nevertheless, to account for the \ac{exo} heading angle $\psi_k$, expressing $\vartheta_{k,\ell}$ in the local coordinate frame is essential for accurate shape estimation. Accordingly, the angle describing the origin of the measurements in the local coordinate frame is given by
\begin{equation}
    \vartheta_{k,\ell}^\mrm{L} = \operatorname{arg}(u_{k,\ell}^y, u_{k,\ell}^x) - \psi_k.
\end{equation}
\textls[-6]{Thus, $r_{k,\ell} = f(\vartheta^\mrm{L}_{k,\ell})$ describes the \ac{exo} shape in the local coordinate frame, and the augmented state vector for joint shape and trajectory estimation is defined as~\cite{Wahlstrom2015}}
\begin{equation}
    \mbf{x}_k = \vect{x_k^c,\; y_k^c,\; \psi_k\;, v_k^x\;, v_k^y\;, \Dot{\psi}_k\;, \mbf{f}_\ast^T}^T \in \mbb{R}^{6+D},
    \label{eq: stateAll}
\end{equation}
where $x_k^c$ and $y_k^c$ denote the coordinates of the center point $\mbf{c}_k$ along the $x$ and $y$ axes, respectively, $\psi_k$ is the heading angle, $v_k^x$ and $v_k^y$ denote the velocities along the $x$ and $y$ directions, respectively, and $\Dot{\psi}_k$ is the turn rate. Furthermore, the initial state distribution and dynamic model for the overall process are given by, respectively,
\begin{subequations}
\begin{align}
    p\lp{\mbf{x}_0} &= \mcl{N}\lp{\mbf{m}_0, \mbf{P}_0} \label{eq: PriorEq},\\ 
    p\lp{\mbf{x}_k \;|\; \mbf{x}_{k-1}} &= \mcl{N}\lp{\mbf{x}_k \;|\; \mbf{F}_{k-1}\mbf{x}_{k-1}, \mbf{Q}_{k-1}}, \label{eq: SdynEq}
\end{align}
\end{subequations}
\textls[-6]{where $\mbf{m}_0 = [{\mbf{m}^{c}_0}^T,\; \mbf{0}_{4+D}^T]^T$ denotes the initial mean, with $\mbf{m}^c_0 = [x_0^c,\; y_0^c]^T$ representing the prior of the center position, and $\mbf{P}_0 = \operatorname{blkdiag}(\sigma_{c_0}^2\mbf{I}_2, \mbf{I}_4, \mbf{C}_\ast)$ denotes the covariance matrix of \eqref{eq: PriorEq}. In \eqref{eq: SdynEq}, the state transition matrix and process noise covariance matrix are defined as $\mbf{F}_k = \operatorname{blkdiag}(\mbf{F}^\mrm{Trj}_k, \mbf{F}^\mrm{GP}_k)$ and $\mbf{Q}_k = \operatorname{blkdiag}(\mbf{Q}^\mrm{Trj}_k, \mbf{Q}^\mrm{GP}_k)$, respectively. Under the constant-velocity model~\cite{Sarkka2013}, the trajectory state transition and process noise covariance matrices are given by $\mbf{F}^\mrm{Trj}_k = \lb{\begin{smallmatrix} 1 & \Delta_k \\ 0 & 1 \end{smallmatrix}} \otimes \mbf{I}_3$ and $\mbf{Q}^\mrm{Trj}_k = \lb{\begin{smallmatrix} {\Delta_k^3}/{3} & {\Delta_k^2}/{2} \\ {\Delta_k^2}/{2} & \Delta_k \end{smallmatrix}} \otimes \operatorname{diag}(\sigma_{x_c}^2, \sigma_{y_c}^2, \sigma_\psi^2)$, where $\sigma_{x_c}^2$  and $\sigma_{y_c}^2$ are the process noise variances for position, while $\sigma_\psi^2$ is the process noise variance for the heading state. Accordingly, the measurement model can be expressed in terms of $\mbf{x}_k$ as}
\begin{align}
    \hat{\mbf{p}}_{k,\ell} &= \mbf{c}_k + \mbf{u}_{k,\ell} \lp{\mbf{C}\lp{\vartheta_{k,\ell}^\mrm{L}, \bs{\vartheta}_\ast}\mbf{C}_\ast^{-1} \mbf{f}_\ast} +  \mbf{n}_{k,\ell} \nonumber\\
    &= \mbf{a}_{k,\ell}\lp{\mbf{x}_k} +  \mbf{n}_{k,\ell},
\label{eq: MeasFinal}
\end{align}
\textls[-6]{where $\mbf{n}_{k,\ell} = \mbf{u}_{k,\ell}\mbf{n}^\mrm{GP}_{k,\ell} + \mbf{n}^\mrm{p}_{k,\ell} \sim \mcl{N}(\mbf{0}, \, \mbf{u}_{k,\ell}\mbf{R}\!^\mrm{GP}_{k,\ell}\mbf{u}^T_{k,\ell} + \mbf{R}\!^\mrm{p}_{k,\ell})$, and $\mbf{R}\!^\mrm{GP}_{k,\ell}$ is calculated as in \eqref{eq: GP_R} using $\vartheta_{k,\ell}^\mrm{L}$. Since the measurement model in \eqref{eq: MeasFinal} is nonlinear, an \ac{ekf} is employed. All resolved measurements at time step $k$ are stacked into $\hat{\mbf{p}}_k = [\hat{\mbf{p}}_{k,1}^T,\ldots,\hat{\mbf{p}}_{k,\hat{L}_k}^T]^T \in \mathbb{R}^{2\hat{L}_k}$, and the corresponding measurement functions into $\mbf{a}_k(\mbf{x}_k) = [\mbf{a}_{k,1}^T(\mbf{x}_k),\ldots,\mbf{a}_{k,\hat{L}_k}^T(\mbf{x}_k)]^T$. The measurement distribution is then approximated as}
\begin{equation}
     p(\hat{\mbf{p}}_k \mid \mbf{x}_k) \simeq \mathcal{N}\!\left(\hat{\mbf{p}}_k \mid \mbf{a}_k(\mbf{x}_k),\mbf{R}_k\right).
\label{eq: SmeasEq}
\end{equation}}
The Jacobian of $\mbf{a}_k(\mbf{x}_k)$ is given by $\mbf{A}_k(\mbf{x}_k)\ \!\!=\! \pdl{\,}{\mbf{x}_k}\vect{\mbf{a}_{k,1}^T(\mbf{x}_k),\,\ldots,\,\mbf{a}_{k,\hat{L}_k}^T(\mbf{x}_k)}^T\! \in  \mathbb{R}^{2\hat{L}_k \times (6+D)}$. Its $\ell$-th block row is expressed as
\begin{equation}
  \pdl{\mbf{a}_{k,\ell}\lp{\mbf{x}_k}}{\mbf{x}_k} = \begin{bmatrix}\pdl{\mbf{a}_{k,\ell}\lp{\mbf{x}_k}}{\mbf{c}_k}\! & \pdl{\mbf{a}_{k,\ell}\lp{\mbf{x}_k}}{\psi_k}\! & \mbf{0}_{2\times3}\! & \pdl{\mbf{a}_{k,\ell}\lp{\mbf{x}_k}}{\mbf{f}_\ast}\end{bmatrix}. \label{eq: J_Akl}
\end{equation}
\indent For the derivation of \eqref{eq: J_Akl}, we refer the reader to~\cite[Appendix~B]{Wahlstrom2015}. \textls[-6]{Furthermore, $\mbf{R}_k = \operatorname{blkdiag}(\mbf{R}_{k,1},\ldots,\mbf{R}_{k,\hat{L}_k})$ in \eqref{eq: SmeasEq} denotes the measurement noise covariance matrix, whose $\ell$-th diagonal block is given by}
\begin{equation}
    \mbf{R}_{k,\ell} = \mbf{u}_{k,\ell}\mbf{R}\!^\mrm{GP}_{k,\ell}\mbf{u}^T_{k,\ell} + \mbf{R}\!^\mrm{p}_{k,\ell}.
    \label{eq: MeasCovMat_kl}
\end{equation}
Finally, the \ac{ekf} equations for joint shape and trajectory estimation are given by~\cite{Sarkka2013}
\begin{subequations}
    \label{eq: EKF_Eqs}
    \begin{align}
        \mbf{m}_k^- &= \mbf{F}_{k-1}\mbf{m}_{k-1}, \label{eq: m_pred}\\
        \mbf{P}_k^- &= \mbf{F}_{k-1}\mbf{P}_{k-1}\mbf{F}_{k-1}^T + \mbf{Q}_{k-1}, \label{eq: P_pred}\\*
        \mbf{v}_k &= \hat{\mbf{p}}_k - \mbf{a}_k(\mbf{m}_k^-), \label{eq: Inov_Mean}\\
        \mbf{S}_k &= \mbf{A}_k\lp{\mbf{m}_k^-}\mbf{P}_k^-\mbf{A}^T_k\lp{\mbf{m}_k^-} + \mbf{R}_k, \label{eq: Inov_Cov}\\
        \mbf{K}_k &= \mbf{P}_k^- \mbf{A}_k^T(\mbf{m}_k^-)\mbf{S}_k^{-1}, \label{eq: K_Gain}\\
        \mbf{m}_k &= \mbf{m}_k^- + \mbf{K}_k\mbf{v}_k, \label{eq: m_est}\\
        \mbf{P}_k &= \mbf{P}_k^- - \mbf{K}_k\mbf{S}_k\mbf{K}_k^T, \label{eq: P_est}
    \end{align}
\end{subequations}
where \eqref{eq: m_pred} and \eqref{eq: P_pred} are the \ac{ekf} prediction steps, and \eqref{eq: Inov_Mean}--\eqref{eq: P_est} are the update steps performed when measurements are available at time step $k$.
\vspace{-0.05cm}
\subsubsection{Prior Initialization in Bistatic Sensing}
\vspace{-0.05cm}
\textls[-6]{\blue{Proper initialization of the center-position prior mean $\mbf{m}^c_0$ in \eqref{eq: PriorEq} is essential for accurate estimation using the \ac{ekf} defined in \eqref{eq: EKF_Eqs}. Since bistatic sensing relies on a single \ac{tx}/\ac{rx} pair, the collected measurements originate only from the \emph{visible contour subset} $\mcl{C}_k^\mrm{FoV}$, which depends on the \ac{exo} position and heading angle. This limits the accuracy of an initial center estimate obtained solely from the available measurements. To address this, the $\hat{L}_0$ measurements collected at $k \!=\! 0$ and gathered in $\hat{\mbf{p}}_0$ are used to generate $n_\mrm{s}$ candidate initial center priors by sampling from a Gaussian distribution centered at their sample mean, with covariance $\mbf{P}_0^c = \sigma^2_{c_0}\mbf{I}_2$. Each candidate is generated as
\begin{equation}
    \mbf{m}_{0,\mu}^c = \vect{\frac{1}{\hat{L}_0}\sum_{\ell = 1}^{\hat{L}_0} \hat{x}_{0,\ell}, \; \frac{1}{\hat{L}_0}\sum_{\ell = 1}^{\hat{L}_0} \hat{y}_{0,\ell}}^T + \bs{\Psi}\mbf{z}_{\mu},
\end{equation}
where $\hat{\mbf{p}}_{0,\ell} = [\hat{x}_{0,\ell}, \hat{y}_{0,\ell}]^T$, $\bs{\Psi}$ is the Cholesky factor satisfying $\mbf{P}_0^c = \bs{\Psi}\bs{\Psi}^T$, and $\mbf{z}_{\mu} \sim \mcl{N}(\mbf{0}, \mbf{I}_2)$ for $\mu \in \{1, \dots, n_\mrm{s}\}$. An \ac{ekf} is run for each candidate, and the initial prior is selected as $\widehat{\mbf{m}}_0^c = \mbf{m}_{0,\mu^\star}^c$, where $\mu^\star$ minimizes the average negative predictive log-likelihood and is given by
\begin{equation}
    \mu^\star = \arg\min_{\mu} \lc{\frac{1}{2n_\mrm{K}}\!\! \sum_{k=0}^{n_\mrm{K}-1}\!\!\lp{\ln\lvert\mbf{S}_{k,\mu}\rvert + \mbf{v}_{k,\mu}^T \mbf{S}_{k,\mu}^{-1} \mbf{v}_{k,\mu}}},
    \label{eq: cost}
\end{equation}
where the sum spans the entire observation window and $\mbf{S}_{k,\mu} \succ \mbf{0}$ is required. Herein, $\mbf{v}_{k,\mu}$ and $\mbf{S}_{k,\mu}$ denote the innovation and innovation covariance matrix of the $\mu$-th candidate \ac{ekf}. The selected candidate is determined after the full observation window has been processed.}}
\subsubsection{FIM Derivation for Measurement Noise Covariance}
\textls[-6]{Importantly, the noise in bistatic measurements must be properly characterized to construct the measurement noise covariance matrix in \eqref{eq: MeasCovMat_kl}, where $\mbf{R}\!^\mrm{GP}_{k,\ell}$ arises from \ac{rgp} as defined in \eqref{eq: GP_R} and depends on both test and training inputs, while $\mbf{R}\!^\mrm{p}_{k,\ell}$ accounts for the bistatic measurement noise. In the state of the art, measurement variances are often assumed to be known \emph{a priori}~\cite{Baum2014, Yang2019, Wahlstrom2015, Aftab2019, Yang2025}, whereas in practice they are often unavailable. Therefore, a bound-based approximation of the bistatic measurement noise covariance is obtained from the analytically derived \ac{fim} and subsequently incorporated into the innovation covariance $\mbf{S}_k$ defined in \eqref{eq: Inov_Cov}. To begin with, using \eqref{eq: H_est}, the likelihood of the $\ell$-th measurement from $\mcl{C}_k^\mrm{FoV}$ at time step $k$ is given by
\begin{align}
    &p\lp{\mbf{\widetilde{h}}^\kl}= \prod_{m = 0}^{M_s - 1}\! \prod_{n = 0}^{N_a -1}
    \frac{1}{\lp{\pi \widetilde{\sigma}^2_{w_s}}^{N_\rx}}
    \exp\!\Big(-\frac{1}{\widetilde{\sigma}^2_{w_s}} \lVert \mbf{\widetilde{h}}^\kl_{n,m} - \beta_\kl \nonumber \\ 
    &\times\!e^{-j2\pi n\Delta_f \tau_\kl} e^{j2\pi mT_s f_{\mrm{D}_\kl}}\mbf{a}_\rx(\theta_\kl)\mbf{a}_\tx^H(\phi_\kl)\mbf{f}^s_\tx \rVert^2\Big).
\end{align}
Herein, $\mbf{\widetilde{h}}^\kl_{n,m}$ denotes the part of the observation in \eqref{eq: H_est} originating from the $\ell$-th scattering point, together with the noise, and $\mbf{\widetilde{h}}^\kl$ collects these observations over all subcarriers and \ac{ofdm} symbols. Defining the unknown parameters in $\mbf{\widetilde{h}}^\kl$ yields 
$\bs{\eta}_\kl = [\beta^R _\kl,  \beta^I _\kl,  f_{\mrm{D}_\kl},   \phi _\kl,  \tau_\kl, \theta _\kl]^T \in \mbb{R}^6,$
where $\beta^R _\kl = \Re(\beta _\kl)$ and $\beta^I _\kl = \Im(\beta _\kl)$. Hence, by utilizing the unknown parameter vector $\bs{\eta}_\kl$, the \ac{fim} $\mcl{I}(\bs{\eta}_\kl) \in \mbb{R}^{6 \times 6}$ can be calculated as~\cite{Kay1993}
\begin{equation}
    \bs{\mcl{I}}\lp{\bs{\eta}_\kl} =  -\mbb{E} \lb{\pdd{\ln p\lp{\mbf{\widetilde{h}}^\kl \mid  \bs{\eta}_\kl}}{ \bs{\eta}^2_\kl}}.
    \label{eq: FIM_ii}
\end{equation}
\textls[-6]{Detailed \ac{fim} derivations for the sensing channel parameters in \eqref{eq: FIM_ii} are provided in Appendix~\ref{app: A}. The \ac{fim} depends on the \ac{ofdm} parameters, the number of sensing antennas, and the \ac{rcs} of the $\ell$-th resolved point, such that increasing the system bandwidth and the number of antennas significantly enhances the inference of multiple points originating from the \ac{exo}, particularly at \ac{mmWave} bands. Notably, the \ac{rcs} of a vehicle at \ac{mmWave} frequencies typically ranges between $100$ and $300$\,m$^2$~\cite{Nataraja2025}, further motivating the adoption of \ac{exo} models over conventional \ac{ps}-based approaches.}  \\
\indent \textls[-6]{Thereafter, the objective is to quantify the noise in the position estimates $\mbf{\hat{p}}_{k,\ell}$ obtained through \ac{aoa}/delay pairs, corresponding to the $\ell$-th measurement at time step $k$. To this end, the \ac{fim} can be partitioned as}
\begin{equation}
    \bs{\mcl{I}}\lp{\bs{\eta}_\kl} =
    \begin{bmatrix}
        \lb{\bs{\mcl{I}}\lp{\bs{\eta}_\kl}}_\sss{1:4,1:4} &
        \lb{\bs{\mcl{I}}\lp{\bs{\eta}_\kl}}_\sss{1:4,5:6}
        \\[6pt]
        \lb{\bs{\mcl{I}}\lp{\bs{\eta}_\kl}}_\sss{1:4,5:6}^{T} &
        \lb{\bs{\mcl{I}}\lp{\bs{\eta}_\kl}}_\sss{5:6,5:6}
    \end{bmatrix}.
\end{equation}
Subsequently, the \ac{efim} for delay and \ac{aoa} is obtained by taking the Schur complement of the nuisance-parameter block $\lb{\bs{\mcl{I}}\lp{\bs{\eta}_\kl}}_\sss{1:4,1:4}$ and is given by
\begin{align}     \lb{\bs{\mcl{I}}_e\!\lp{\bs{\eta}_\kl}}_\sss{5:6,5:6} &= \lb{\bs{\mcl{I}}\lp{\bs{\eta}_\kl}}_\sss{5:6,5:6}       - \lb{\bs{\mcl{I}}\lp{\bs{\eta}_\kl}}^T_\sss{1:4,5:6}\nonumber\\       &\times \lb{\bs{\mcl{I}}\lp{\bs{\eta}_\kl}}^{-1}_\sss{1:4,1:4} \lb{\bs{\mcl{I}}\lp{\bs{\eta}_\kl}}_\sss{1:4,5:6}.     \label{eq: EFIM} 
\end{align}}%
Based on \eqref{eq: EFIM}, the \ac{efim} for the scattering-point position is obtained by transforming the delay/\ac{aoa} information to Cartesian coordinates. Defining the mapping $\Phi\colon \mbf{p}_\kl \mapsto [\tau_\kl,\,\theta_\kl]^T$,
the EFIM of $\mbf{p}_\kl$ is given by
\begin{equation}
    \bs{\mcl{I}}_e\lp{\mbf{p}_\kl} = \mbf{T}_{\Phi}^T \lb{\bs{\mcl{I}}_e\!\lp{\bs{\eta}_\kl}}_{5:6,5:6} \mbf{T}_{\Phi},
    \label{eq: EFIM_p}
\end{equation}
where $\mbf{T}_{\Phi} = \partial[\tau_\kl,\,\theta_\kl]^T / \partial\mbf{p}_\kl^T \in \mathbb{R}^{2\times 2}$ is the Jacobian of $\Phi$, derived in Appendix~\ref{app: B}. Finally, the measurement noise covariance matrix is approximated by the inverse of the EFIM as
\begin{equation}
    \mbf{R}^\mrm{p}_\kl \approx \operatorname{diag}\lp{\bs{\mcl{I}}^{-1}_e\!\lp{\mbf{p}_\kl}}.
    \label{eq: Bi_Meas_FIM_Cov}
\end{equation}
\textls[-6]{Herein, \eqref{eq: Bi_Meas_FIM_Cov} characterizes the bistatic measurement noise\footnotemark{} and is incorporated into \eqref{eq: MeasCovMat_kl} to obtain the measurement noise covariance matrix. The resulting covariance matrix is subsequently utilized in the \ac{ekf} equations defined in \eqref{eq: EKF_Eqs} to jointly estimate the shape and trajectory, namely $\mcl{\widehat{C}}_k$, $\hat{\mbf{c}}_k$, and $\hat{\psi}_k$, at time step $k$ through the proposed framework. \footnotetext{\blue{Position errors of closely-spaced scattering points may be correlated, and the components of the position error of each point may also be correlated. The block-diagonal $\mbf{R}_k$ and the diagonal $\mbf{R}\!^\mrm{p}_{k,\ell}$ in \eqref{eq: Bi_Meas_FIM_Cov} neglect these correlations to simplify covariance modeling in the processing chain. Provided that $\mbf{P}_k^-$ and $\mbf{R}\!^\mrm{GP}_{k,\ell}$ are positive semidefinite, strictly positive diagonal entries of $\mbf{R}\!^\mrm{p}_{k,\ell}$ ensure a positive definite innovation covariance $\mbf{S}_k$ in \eqref{eq: Inov_Cov}, which is crucial for filtering operations.}}}
\vspace{0.05cm}
\subsection{\blue{Computational Complexity Analysis}}
\textls[-6]{\blue{We next quantify the per-time-step complexity in terms of real-valued operations. Spatial smoothing and constructing $\mcl{T}(\tilde{\mbf{H}}_{\mrm{smth}}^k)$ require $\mcl{O}(M_s\Omega N_{\mrm{snap}})$ and $\mcl{O}(\Omega N_{\mrm{snap}})$ operations, respectively, where the latter exploits the sparsity of $\mbf{Q}_{2l+1}$ and $\mbf{\Pi}_l$, with $4l+1$ and $l$ nonzero elements. For $\Omega > 2N_{\mrm{snap}}$, the economy-size \ac{svd}, which provides the rank-$\hat{L}_k$ signal subspace and the singular values reused by the \ac{mdl} criterion, requires $\mcl{O}(\Omega N_{\mrm{snap}}^2)$ operations, while the direct \ac{mdl} evaluation requires $\mcl{O}(N_{\mrm{snap}}^2)$ operations. The selection matrices depend only on the smoothing-window dimensions and are constructed once. Since $\hat{L}_k\leq\Omega$, applying them, computing the \ac{tls} solutions, and the subsequent \ac{evd} require $\mcl{O}(\Omega\hat{L}_k^2)$. For numerical stability, the inversions of $\mbf{C}_\ast$, $\mbf{S}_k$, and the \ac{fim} block in \eqref{eq: EFIM} are computed using Cholesky factorization, with a small diagonal loading added to $\mbf{C}_\ast$ to ensure positive definiteness; since $\mbf{C}_\ast$ is time-invariant, its factorization is computed once at a cost of $\mcl{O}(D^3)$. Exploiting the structured state transition, each \ac{gp}-based \ac{ekf} recursion requires $\mcl{O}(\hat{L}_kD^2)$ for $1\leq\hat{L}_k\leq D$, dominated by the innovation covariance, Kalman gain, and posterior covariance calculations in \eqref{eq: Inov_Cov}, \eqref{eq: K_Gain}, and \eqref{eq: P_est}, respectively, as well as the evaluation of $\mbf{A}_k$. Since the $n_s$ candidate \acp{ekf} in \eqref{eq: cost} share the same sensing output, the prior selection scales only the filtering cost, resulting in $\mcl{O}(n_s\hat{L}_kD^2)$ per time step. Finally, for a fixed observation duration, decreasing $\Delta_k$ increases $n_\mrm{K}$ and thus the number of sensing and filtering updates, while the accumulated filtering cost scales with the total number of processed scattering-point measurements.}}
\vspace{0.0cm}
\section{Environment-aware Communication}
\label{section_4}
\textls[-6]{The \ac{ue} with $N_\ue$ antennas is positioned at $\mbf{p}_\ue = [x_\ue,\, y_\ue]^T$ and leverages the same \ac{ofdm} waveform operating at the \ac{mmWave} carrier frequency $f_\mrm{c}$ used for sensing to communicate with \ac{bs}$_1$, which simultaneously serves as the sensing \ac{tx} at the initial time. Since \ac{mmWave} propagation is highly susceptible to \ac{los} blockage by objects, severe signal degradation can occur due to the sparse nature of the channel and the significantly higher attenuation of \ac{nlos} links compared to the \ac{los} link~\cite{Kutty2016}. Therefore, proactive blockage mitigation is essential for reliable communication. By exploiting the \ac{exo} sensing information, potential \ac{los} blockages can be detected \textit{a priori}, thereby enabling reliable communication by switching between \ac{bs}$_1$ and \ac{bs}$_2$.}\\
\textls[-6]{\indent To begin with, assuming that the channel remains stationary within time step $k$, the narrowband discrete channel model $\mbf{G}^{i_k}_{n,m} \in \mbb{C}^{N_\ue \times N_\bss}$ between \ac{bs}$_{i_k}$ and the \ac{ue} is given by 
\begin{align}
    \mbf{G}^{i_k}_{n,m} &= \mbf{G}^{\mrm{LoS},i_k}_{n,m} + \mbf{G}^{\mrm{NLoS},i_k}_{n,m} = \sum_{b=0}^{B-1}\alpha_b^{i_k} \mbf{a}_\ue\lp{\theta_b^{i_k}} \mbf{a}^H_\bss\lp{\phi_b^{i_k}}, 
    \label{eq: Comm_Chnl}
\end{align}
where $i_k \in \{1, 2\}$ is the \ac{bs} index at time step $k$, $b = 0$ corresponds to the \ac{los} path, and the remaining $B-1$ paths represent the \ac{nlos} multipath components. The channel gain for the \ac{los} path is $\alpha_0^{i_k} \!=\! \sqrt{{K}/{\gamma_0^{i_k}(K + 1)}}$, whereas for $b > 0$, $\alpha_b^{i_k} \!=\! \sqrt{{1}/{\gamma_b^{i_k}(K + 1)}} \,\bar{\alpha}_b^{i_k}$, where $K$ denotes the Rician $K$-factor representing the ratio between the power of the deterministic \ac{los} path and that of the scattered \ac{nlos} paths. $\gamma_b^{i_k} = (4\pi d_b^{i_k}/ \lambda_c)^2$ is the free-space path loss with $d_b^{i_k}$ being the propagation distance of the $b$-th path, and $\bar{\alpha}_b^{i_k} \sim \mcl{CN}(0, 1/(B-1))$. The received signal at the \ac{ue} can be expressed as}
\begin{equation}
    y^{k}_{n,m} =  \mbf{f}^H_\ue \lp{ \mbf{G}^{i_k}_{n,m} \mbf{f}_\bss x^k_{n,m} + \mbf{w}^c_{n,m}},
\end{equation}
\textls[-0]{\blue{where $\mbf{f}_\ue = \mbf{a}_\ue\lp{\theta_c}/\sqrt{N_\ue} \in \mbb{C}^{N_\ue \times 1}$ is the analog combiner and $\mbf{f}_\bss = \sqrt{P_c/N_\bss}\,\mbf{a}_\bss\lp{\phi_c} \in \mbb{C}^{N_\bss \times 1}$ is the analog precoder or beamformer, steered toward the \ac{los} \ac{aoa} $\theta_c$ at the \ac{ue} and the \ac{los} \ac{aod} $\phi_c$ at \ac{bs}$_{i_k}$, respectively. Herein, $P_c$ denotes the transmit power allocated to the communication beam, and $\mbf{w}^c_{n,m} \in \mbb{C}^{N_\ue \times 1}$ is the \ac{awgn} vector with entries distributed as $\mcl{CN}(0, \sigma^2_{w_c})$.}\\
\indent To address potential \ac{los} blockage caused by an \ac{exo}, we propose an environment-aware communication scheme that exploits the predicted \ac{exo} parameters, namely the center position, heading angle, and shape, to mitigate blockage by enabling handover between the two \acp{bs} utilized for bistatic sensing. The proposed approach leverages the geometric relationships among the \ac{ue}, \acp{bs}, and \ac{exo}, rather than relying solely on stochastic-geometry-based schemes~\cite{Bai2014, Kumar2021, Cui2025}. Using $\mbf{m}_k^-$ defined in \eqref{eq: m_pred}, the predicted radial function values $\hat{\mbf{f}}_k^- = [\mbf{m}_k^-]_\sss{7:(6+D)}$, center position $\mbf{\hat{c}}_k^- = [\mbf{m}_k^-]_\sss{1:2}$, and heading angle $\hat{\psi}_k^- = [\mbf{m}_k^-]_\sss{3}$ at time step $k$ are obtained, from which the predicted \ac{exo} contour $\mcl{\hat{C}}_k^-$ is reconstructed. Subsequently, the intersection between $\mcl{\hat{C}}_k^-$ and the \ac{los} segment $\mcl{B}_{i_{k-1}} = \{\mbf{p}_{\mrm{BS}_{i_{k-1}}} + t(\mbf{p}_\ue - \mbf{p}_{\mrm{BS}_{i_{k-1}}}) \mid t \in [0,1]\}$~\cite{Bai2014}, connecting the \ac{ue} and \ac{bs}$_{i_{k-1}}$, is computed to determine the blockage indicator $\kappa_k$, given by}
\begin{equation} 
\kappa_k = 
\begin{cases} 1, & \text{if } \mcl{\hat{C}}_k^- \cap \mcl{B}_{i_{k-1}} \neq \emptyset,\\ 
0, & \text{if } \mcl{\hat{C}}_k^- \cap \mcl{B}_{i_{k-1}} = \emptyset, 
\end{cases}
\label{eq: kappa_k}
\end{equation} 
where $\kappa_k = 1$ indicates that the \ac{los} path between the \ac{ue} and \ac{bs}$_{i_{k-1}}$ is predicted to be blocked by the \ac{exo} at time step $k$. Accordingly, to mitigate predicted \ac{los} blockage,  the \ac{bs} index $i_k$ for time step $k$ is selected as
\begin{equation}
i_k =
\begin{cases}
i_{k-1}, & \text{if } \kappa_k = 0,\\
\bar{i}_{k-1}, & \text{if } \kappa_k = 1,
\end{cases}
\end{equation}
\textls[-6]{where $\bar{i}_{k-1} \in \{1,2\} \setminus \{i_{k-1}\}$. Herein, a handover occurs when the selected index changes, namely, when $i_k \neq i_{k-1}$, to maintain a \ac{los} connection between the \ac{ue} and the serving \ac{bs}$_{i_k}$. Finally, the blockage indicator $\tilde{\kappa}_k \in \{0,1\}$ of the \ac{los} link to the serving \ac{bs}$_{i_k}$ at time step $k$ is obtained from \eqref{eq: kappa_k} by replacing $\mcl{B}_{i_{k-1}}$ with $\mcl{B}_{i_k}$, and the achievable rate for the $n$-th subcarrier at time step $k$ is 
\begin{equation}
    \mcl{R}_{k}^n = \log_2\lp{1 + \frac{\left|\mbf{f}^H_\ue \lp{(1 - \tilde{\kappa}_k)\mbf{G}^{\mrm{LoS},{i_k}}_{n,m} + \mbf{G}^{\mrm{NLoS},{i_k}}_{n,m}} \mbf{f}_\bss \right|^2}{\sigma^2_{w_c}}}.
    \label{eq: Rate}
\end{equation}
When $\tilde{\kappa}_k\!=\!1$, the \ac{los} contribution in \eqref{eq: Rate} vanishes, and communication relies solely on \ac{nlos} links. Despite the handover capability between \ac{bs}$_1$ and \ac{bs}$_2$, both \ac{los} links may be simultaneously blocked depending on the \ac{exo} position and size, in which case reliable communication cannot be guaranteed.}
\begin{table}[!t]
\centering
\caption{Simulation Parameters}
\label{tab: Sim_Params}
\renewcommand{\arraystretch}{0.99}
\resizebox{0.75\columnwidth}{!}{%
\begin{tabular}{|c|c|}
\hline
\textbf{Parameter} & \textbf{Value} \\
\hline
\hline
Carrier frequency, $f_c$ & 28\,GHz \\
Bandwidth, $BW$ & 100\,MHz \\
Subcarrier spacing, $\Delta_f$ & 120\,kHz \\
Active \ac{ofdm} subcarriers, $N_a$ & 792 \\
Number of \ac{ofdm} symbols, $M_s$ & 20 \\
\ac{cp} duration, $T_\mrm{CP}$ & 0.59\,$\mu$s \\
Modulation order, $M$ & 4 \\
Communication/sensing \ac{tx} power, $P_c$\,/\,$P_s$ & 10\,/\,40\,dBm \\
Sensing \ac{tx}/\ac{rx} antennas, $N_\tx$\,/\,$N_\rx$ & 6\,/\,128 \\
Sensing \ac{tx}/\ac{rx} antenna gains, $G_\tx$\,/\,$G_\rx$ & 20\,/\,10\,dBi \\
Sensing beam direction, $\phi_s$ & 0.938\,rad \\
Smoothing window size, $N_\rx^\mrm{sub} / N_a^\mrm{sub}$ &  117\,/\,781 \\
Noise power spectral density & $-174$\,dBm/Hz \\
Noise figure & 8\,dB \\
\ac{rcs} per measurement, $\sigma^2_\mrm{RCS}$ & 15\,m$^2$ \\
\ac{exo} velocity, $v$ & $-10$\,m/s \\
Sampling interval, $\Delta_k$ & 1\,ms \\
Total number of time steps, $n_K$ & 2000 \\
\hline
\end{tabular}%
}
\end{table}

\section{Numerical Results}
\label{section_5}
\subsection{Simulation Setup and Assumptions}
\begin{figure*}[!t]
    \centering
    \subfloat[\label{fig:a}]{%
        \includegraphics[width=0.33\textwidth]{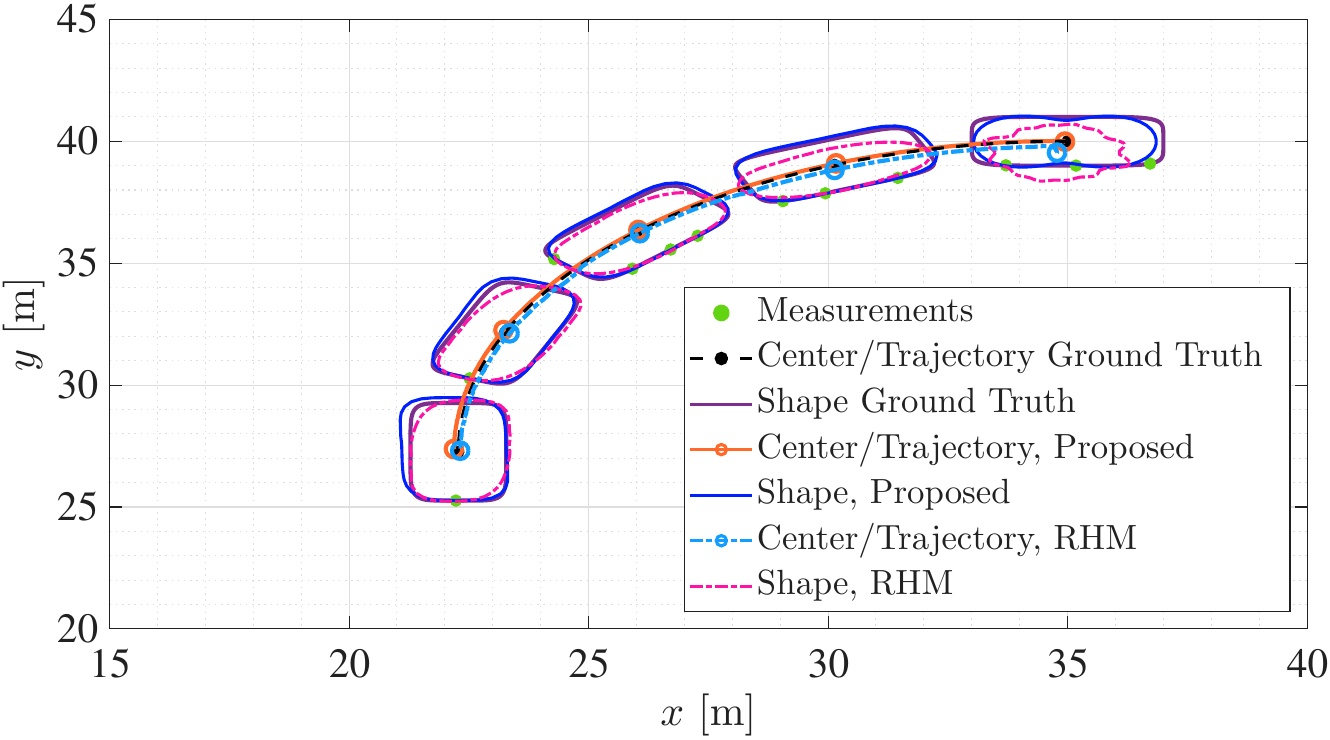}}
    \hfill
    \subfloat[\label{fig:b}]{%
        \includegraphics[width=0.33\textwidth]{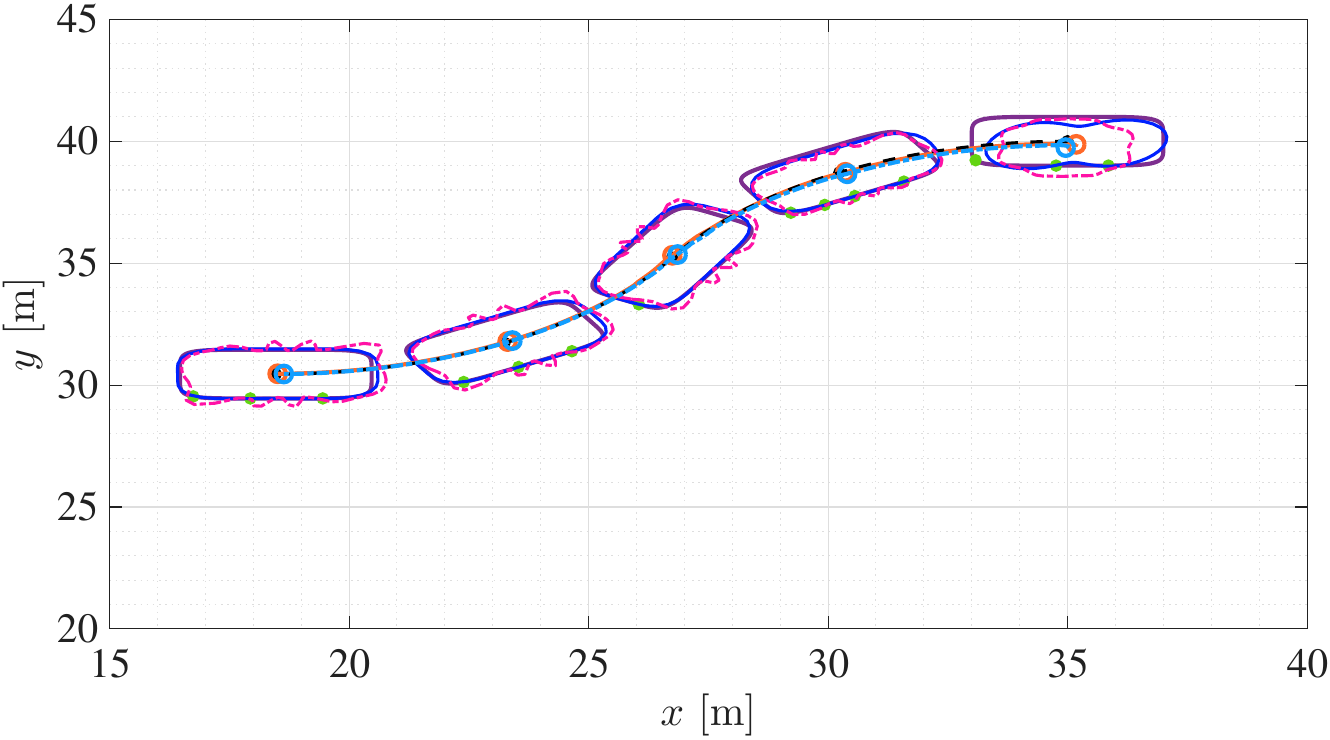}}
    \hfill
    \subfloat[\label{fig:c}]{%
        \includegraphics[width=0.33\textwidth]{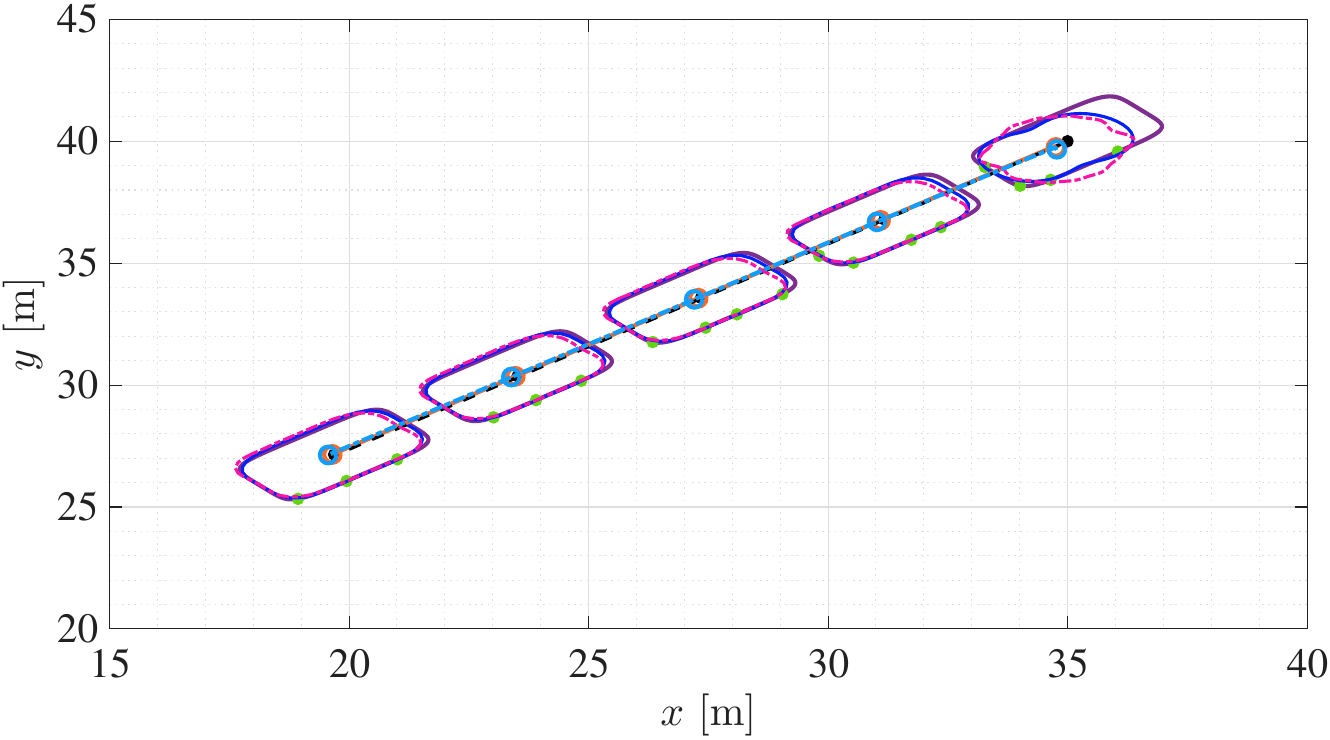}}
    \hfill
    \subfloat[\label{fig:a2}]{%
        \includegraphics[width=0.33\textwidth]{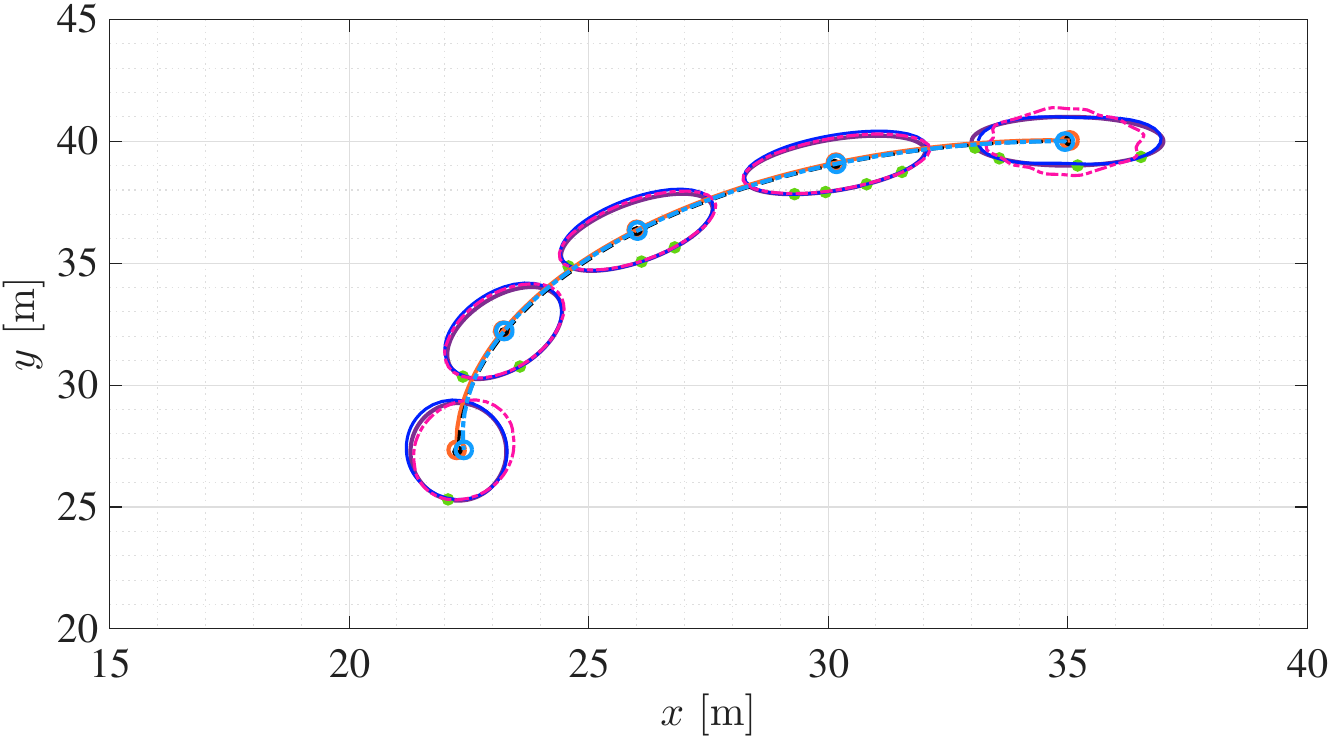}}
    \hfill
    \subfloat[\label{fig:b2}]{%
        \includegraphics[width=0.33\textwidth]{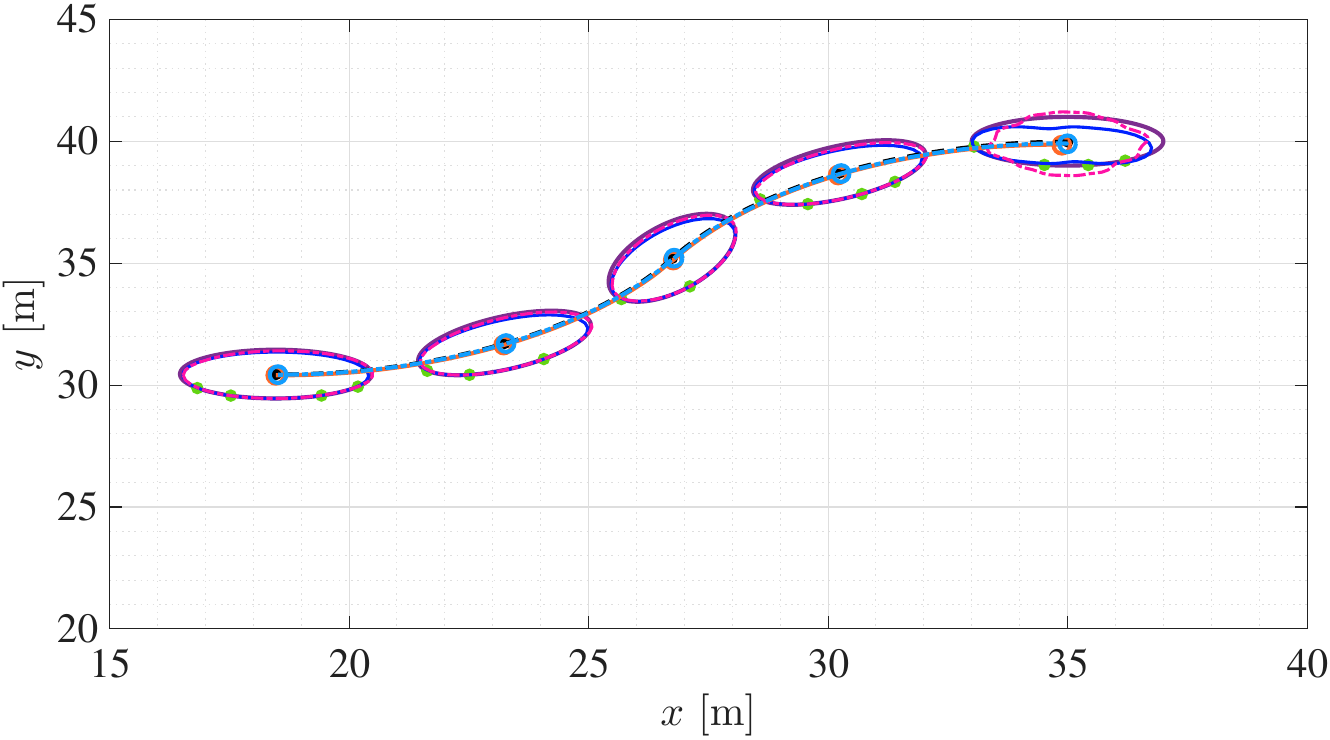}}
    \hfill
    \subfloat[\label{fig:c2}]{%
        \includegraphics[width=0.33\textwidth]{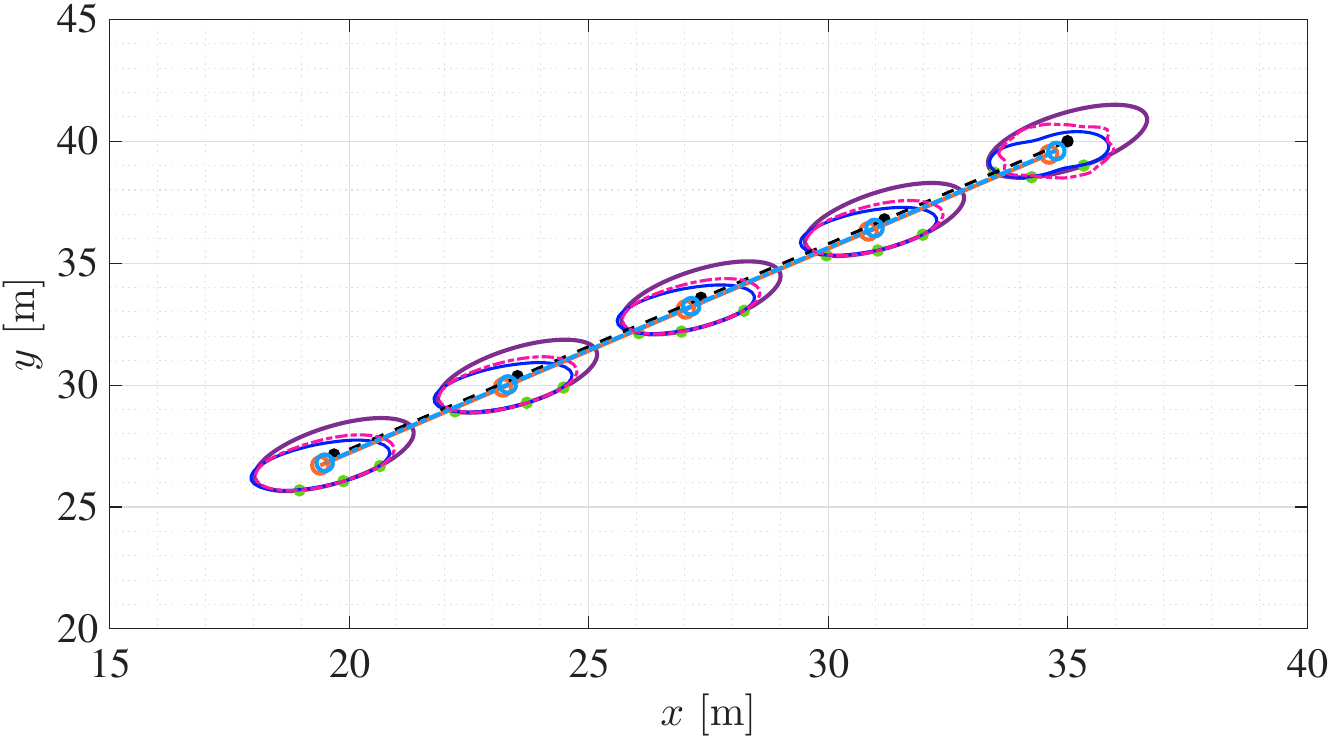}}
    \hfill
    \subfloat[\label{fig:a3}]{%
        \includegraphics[width=0.33\textwidth]{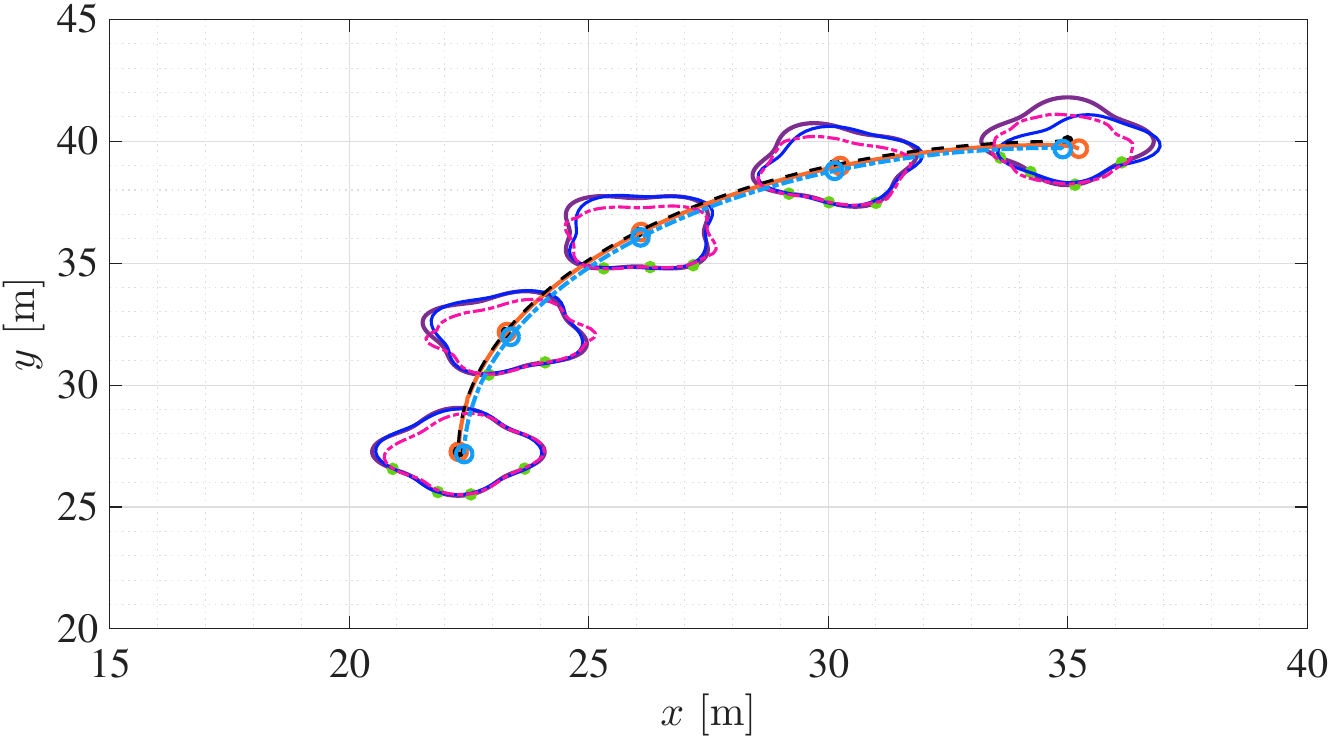}}
    \hfill
    \subfloat[\label{fig:b3}]{%
        \includegraphics[width=0.33\textwidth]{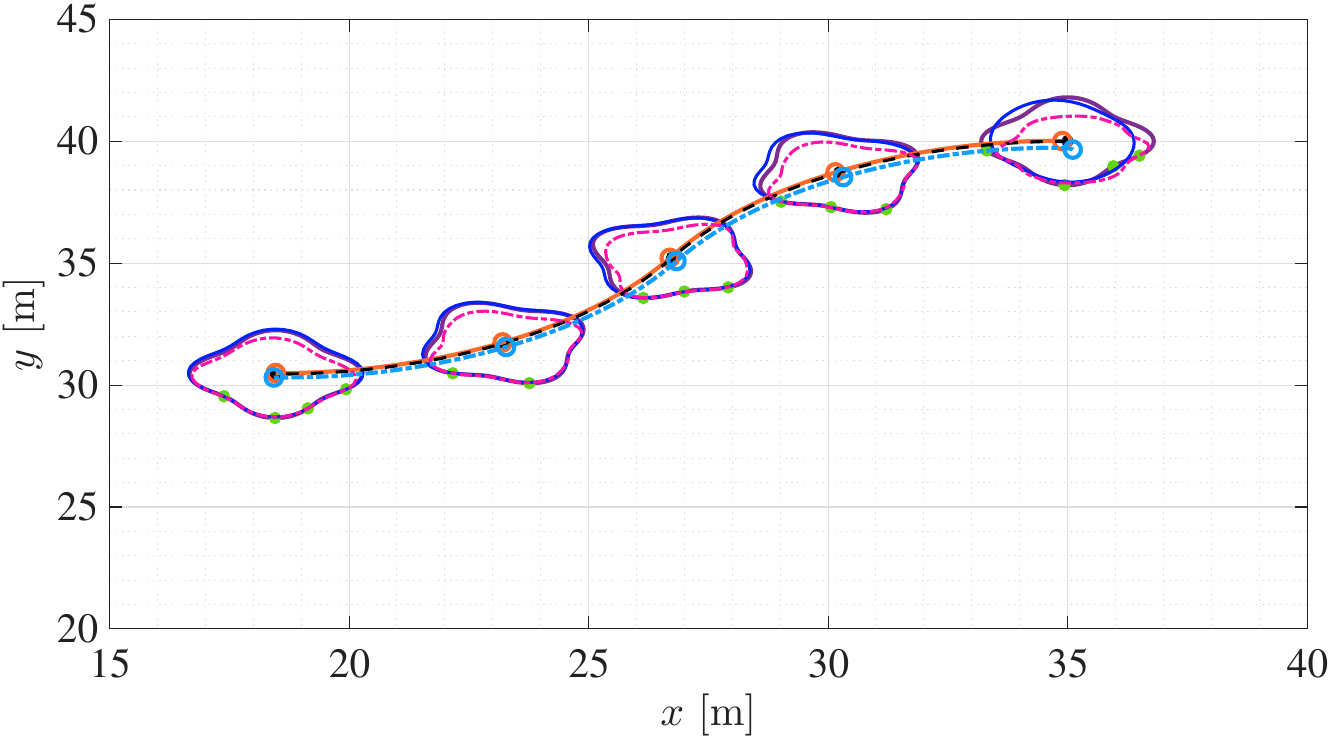}}
    \hfill
    \subfloat[\label{fig:c3}]{%
        \includegraphics[width=0.33\textwidth]{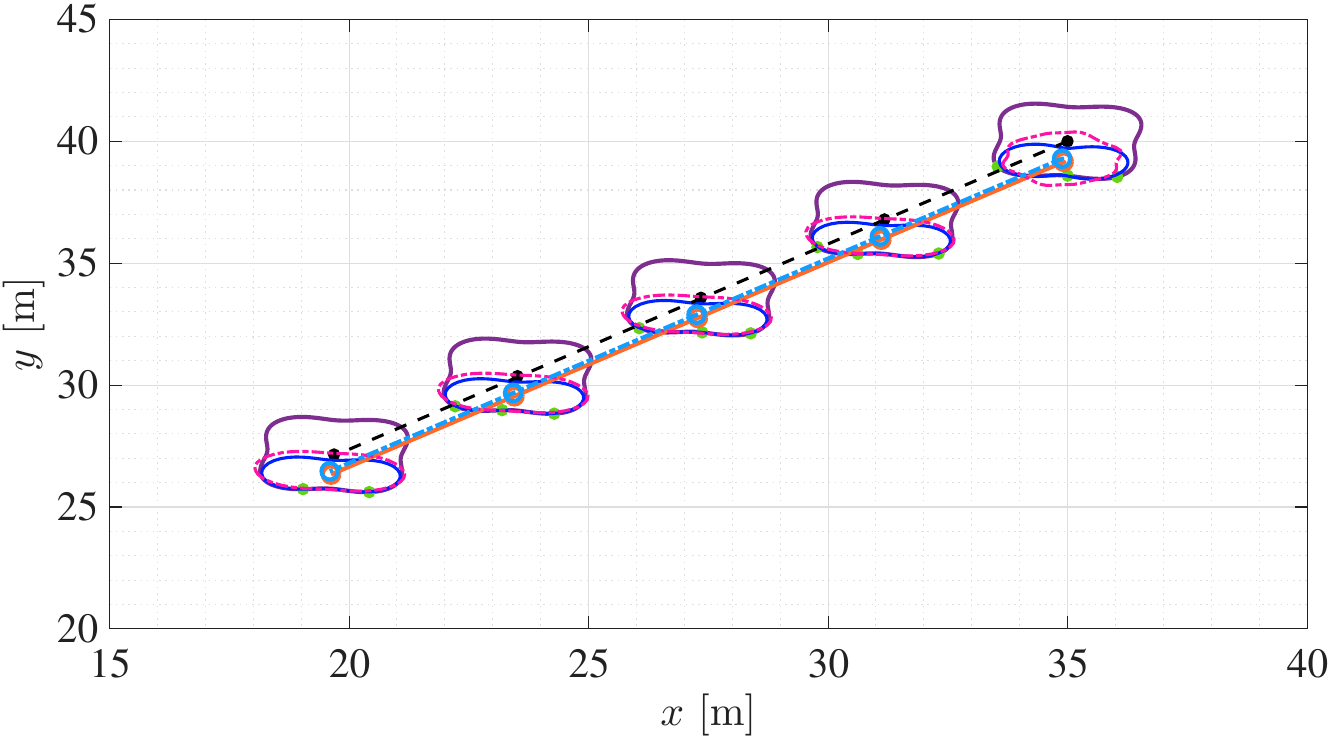}}
    \vspace{-0.0cm}
    \caption{\blue{Shape and trajectory estimation results for the proposed \ac{gp}-based method and the \ac{rhm} baseline, both using the proposed prior initialization procedure, with $\Delta_k = 1$\,ms. Rows correspond to the \ac{exo} shapes: (a)--(c) rounded rectangle, (d)--(f) ellipse, and (g)--(i) star-convex shape. Columns correspond to trajectories T1--T3, from left to right. Measurements originate from the visible contour $\mcl{C}_k^\mrm{FoV}$, and the estimated and ground-truth contours are shown at selected time steps.}}
    \label{fig: Shape_Est_Ress}
\end{figure*}

\textls[-6]{\blue{In this section, the performance of the proposed framework is evaluated through extensive computer simulations, with baseline parameters and assumptions as shown in \tref{tab: Sim_Params}. The sensing \ac{tx} ($\mrm{BS}_1$) and sensing \ac{rx} ($\mrm{BS}_2$) are located at $\mbf{p}_{\tx} = \vect{0,\;0}^T$ and $\mbf{p}_{\rx} = \vect{50,\;0}^T$, respectively, both with an orientation angle of $0^\circ$. The vehicle is modeled as an \ac{exo} with a \ac{2d} shape defined as a rounded rectangle or an ellipse, both with a length of $4$~m and a width of $2$~m, or as a star-convex shape whose radial distance from its center varies between $1.4$~m and $1.8$~m. At each time step $k$, $L_k = \left\lceil n_{\mrm{meas}} S_k/S \right\rceil$ measurements are generated along $\mcl{C}_{k}^{\mrm{FoV}}$ in \eqref{eq: C_LoS}, where $S$ and $S_k$ denote the perimeter of the \ac{exo} and the arc length of $\mcl{C}_{k}^{\mrm{FoV}}$, respectively, and $n_{\mrm{meas}} = 8$ denotes the number of measurements for a fully visible contour, yielding a total \ac{rcs} of $120$~m$^2$, within the typical range for vehicles~\cite{Nataraja2025}. Measurement locations are randomly selected along $\mcl{C}_{k}^{\mrm{FoV}}$, subject to a minimum contour separation of $d_{\min} = S/(4L_k)$ to avoid adjacent measurements being overly close, which can hinder their resolvability in the joint angle/delay domain. In all scenarios, the \ac{exo} starts from the initial center position $\mbf{c}_0 = \vect{35,\;40}^T$ and moves with constant velocity $v$ along its heading axis, where $v<0$ denotes motion opposite to $\psi_k$, with velocity components $v_{k}^{x} = v\cos(\psi_k)$ and $v_{k}^{y} = v\sin(\psi_k)$ at time step $k$, where $\psi_k$ denotes the heading angle.}}\\ 
\indent\textls[-6]{\blue{Furthermore, three trajectories, denoted by T1, T2, and T3 and illustrated in \figref{fig: Shape_Est_Ress}, are considered, each satisfying $\mcl{C}_k^{\mrm{FoV}} \neq \emptyset$ at every time step. In T1, the \ac{exo} follows a curved path, with its heading angle approaching $90^\circ$ toward the end of the trajectory. In T2, the heading angle initially turns toward $60^\circ$, after which the \ac{exo} follows a curved path with a gradually varying heading angle. In T3, the \ac{exo} follows a straight path with a constant heading angle of $40^\circ$. For the \ac{gp}, $D=60$ test angles are uniformly spaced over $[-\pi,\pi]$. The initial \ac{ekf} prior is selected from $50$ candidate samples drawn around the mean of the measurements with a center-position variance of $\sigma_{c_0}^2 = 0.2$~m$^2$. At each time step, the reported sensing performance is averaged over $50$ independent channel realizations. Shape accuracy is evaluated using the \ac{iou}, $\mrm{IoU}_k = \frac{\operatorname{area}(\mcl{A}_k \cap \widehat{\mcl{A}}_k)}{\operatorname{area}(\mcl{A}_k \cup \widehat{\mcl{A}}_k)} \in [0,1]$, where $\mcl{A}_k$ and $\widehat{\mcl{A}}_k$ are the regions enclosed by the ground-truth and estimated contours, respectively, with $1$ indicating perfect overlap and $0$ no overlap. Trajectory accuracy is evaluated using the \ac{rmse} of the \ac{exo} center position. In the communication scenario, the total number of propagation paths is set to $B = 4$, consisting of one \ac{los} path and $B-1=3$ scattered paths. The \ac{ue} position is drawn uniformly according to $\mbf{p}_{\mrm{UE}} \sim \mcl{U}([20, 30] \times [35, 45])$, while the scatterer locations in \eqref{eq: Comm_Chnl} are independently drawn according to $\mbf{p}_b \sim \mcl{U}(\mbf{p}_{\mrm{UE}} + [-25, 20] \times [-25, 20])$ for $b \in \{1,\ldots,B-1\}$. The number of antennas at the communication \ac{tx} ($\mrm{BS}_{i_k}$) is set to $N_\bss = 64$, while the \ac{ue} employs $N_\ue = 4$ antennas. The achievable rate results are averaged over $10^4$ independent \ac{ue} and scatterer realizations.}}\\  
\indent\textls[-6]{\blue{The simulation parameters for both the sensing and communication scenarios are summarized in \tref{tab: Sim_Params}, where the \ac{ofdm} transmission parameters at $28\,\mathrm{GHz}$ follow the 3GPP \ac{5G} \ac{nr} specifications~\cite{3gpp2025} for practical relevance.}}
\begin{table}[t]
\caption{\blue{RMSEs of Initial Center Position for Different Prior Initializations}}
\label{tab: RMSE_Prior}
\centering
\renewcommand{\arraystretch}{1.1}
\resizebox{0.85\columnwidth}{!}{%
\begin{tabular}{|c|c|ccc|}
\hline
\multirow{2}{*}{Trajectory}
& \multirow{2}{*}{Prior Initialization}
& \multicolumn{3}{c|}{ExO center position RMSE [m]} \\ \cline{3-5}
& & Rectangle & Ellipse & Star-convex \\
\hline \hline
\multirow{3}{*}{T1}
& Proposed, $n_s = 50$ & $\mbf{0.4046}$ & $\mbf{0.2622}$ & 0.5145 \\
& RHM, $n_s = 50$ & 0.6925 & 0.4211 & $\mbf{0.4571}$ \\
& Measurement-only & 1.0172 & 0.8160 & 1.1500 \\
\hline \hline
\multirow{3}{*}{T2}
& Proposed, $n_s = 50$ & $\mbf{0.3920}$ & 0.3334 & $\mbf{0.3138}$ \\
& RHM, $n_s = 50$ & 0.4466 & $\mbf{0.2656}$ & 0.4629 \\
& Measurement-only & 1.0360 & 0.7973 & 1.1288 \\
\hline \hline
\multirow{3}{*}{T3}
& Proposed, $n_s = 50$ & $\mbf{0.4837}$ & 0.7609 & 0.8618 \\
& RHM, $n_s = 50$ & 0.4986 & $\mbf{0.5497}$ & $\mbf{0.8055}$ \\
& Measurement-only & 1.0158 & 1.1942 & 1.4016 \\
\hline
\end{tabular}%
}\vspace{-0.0cm}
\end{table}
\subsection{\ac{exo} Sensing Results}
\textls[-6]{\blue{To begin with, for all \ac{exo} models, the \ac{gp} length-scale and signal standard deviation are set to $\varepsilon = \sqrt{1.5}$ and $\sigma_f = 10^{-4}$~m, respectively, where $\sigma_f$ controls the prior uncertainty of the radial function. For a fair comparison, the process noise variances of the center position and heading angle are fixed at $\sigma_{x_c}^2 = \sigma_{y_c}^2 = 10^{-4}$~m$^2$/s$^3$ and $\sigma_{\psi}^2 = 1.745\times 10^{-6}$~rad$^2$/s$^3$, respectively, across all scenarios, although the \ac{ekf} parameters and \ac{gp} hyperparameters could be further tuned for individual scenarios. Under the considered system parameters, the diagonal entries of the bistatic measurement noise covariance approximation $\mbf{R}^\mrm{p}_\kl$ in \eqref{eq: Bi_Meas_FIM_Cov}, which correspond to the modeled position error variances of the scattering points, are small. This indicates the potential for accurate scattering-point position estimates, which serve as measurements for the filter. Given these small modeled variances, the \ac{ekf} and \ac{gp} parameters are selected to maintain numerical stability and a positive definite innovation covariance matrix, i.e., $\mbf{S}_k \succ \mbf{0}$. In addition, consistent with~\cite{Du2023, Gu2026} and our own observations, the sensing \ac{tx} beam should be sufficiently wide to illuminate the entire target and collect as many measurements as possible. Accordingly, $N_\tx = 6$ antennas are used at the sensing \ac{tx}. Importantly, as determined by $\mcl{C}_k^\mrm{FoV}$ in \eqref{eq: C_LoS}, a single \ac{tx}/\ac{rx} pair in bistatic sensing observes at most half of the \ac{exo} contour, depending on the \ac{exo} position and heading angle. Therefore, centrally symmetric \ac{exo} models are used in this work to approximate the top-view outline of a vehicle, and the period in \eqref{eq: PSE} is set to $\omega_\mrm{per} = \pi$, which imposes $f(\bs{\vartheta}_k) = f(\bs{\vartheta}_k + \pi)$ on the radial function and allows unobserved contour portions to be inferred from their observed counterparts. Importantly, the radial function is initialized with a zero prior mean and learned from the measurements, without requiring the \ac{exo} size or a reference shape to be specified in advance.}}\\ 
\indent\textls[-6]{\blue{Finally, the results are compared with the Fourier \ac{rhm}-based \ac{ekf} in~\cite{Baum2014}, originally developed for \ac{exo} tracking outside the \ac{isac} context and adapted here to bistatic \ac{exo} sensing. This baseline uses six harmonics and period $p_w = \pi$, matching the period of the \ac{gp} covariance function, and is configured to estimate a rigid shape from contour measurements. It uses the same kinematic model, process noise, measurements, and center-prior initialization procedure as the proposed method, with its harmonic prior variance matched to the \ac{gp} signal variance.}}
\begin{figure*}[!t]
    \centering
    \subfloat[\label{fig: IoU_T1}]{%
        \includegraphics[width=0.33\textwidth]{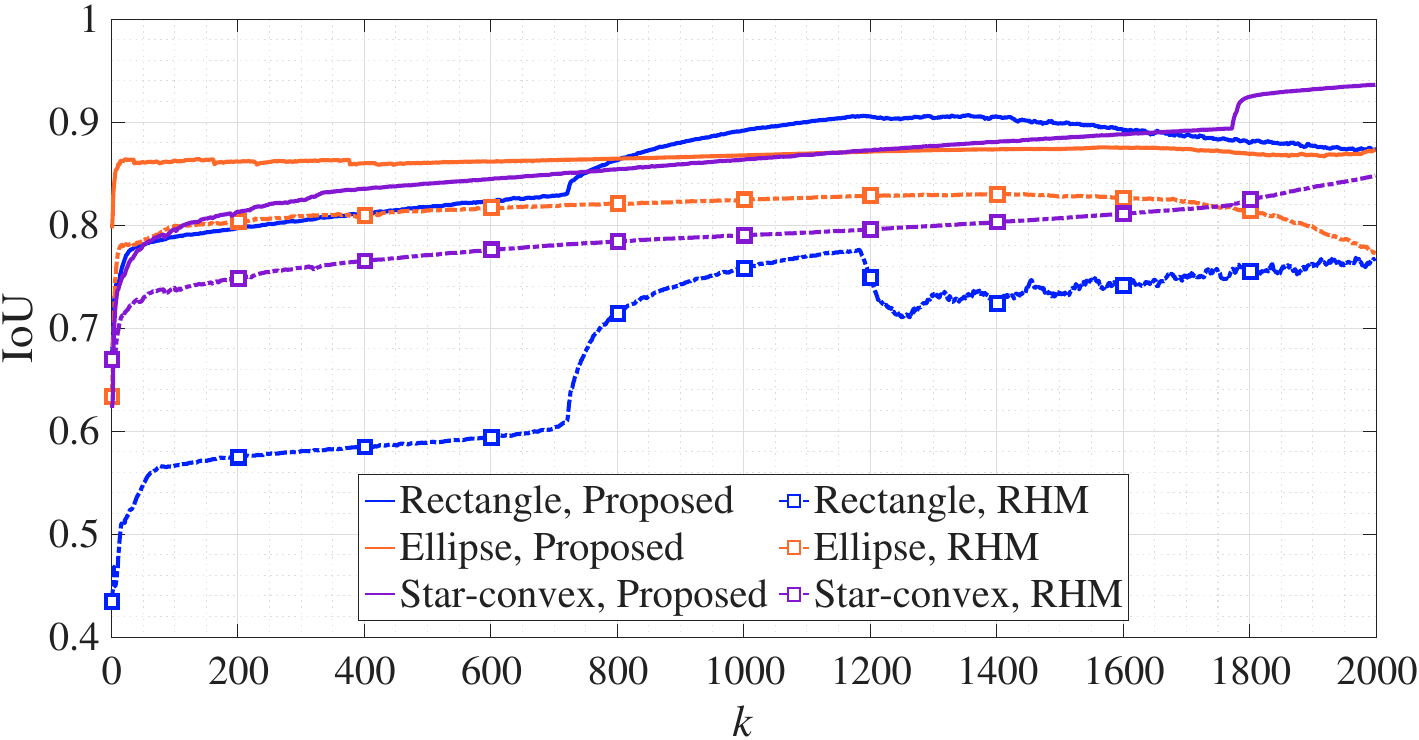}}
    \hfill
    \subfloat[\label{fig: IoU_T2}]{%
        \includegraphics[width=0.33\textwidth]{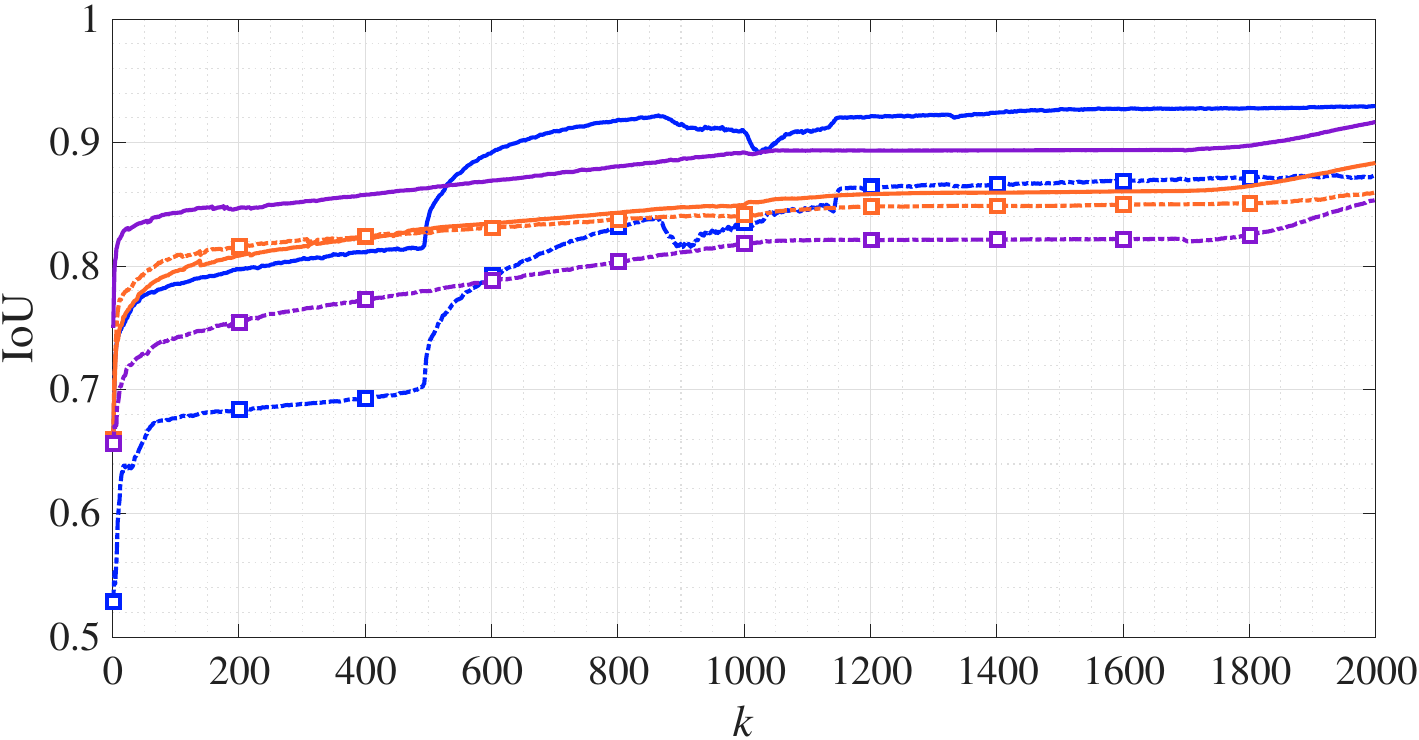}}
    \hfill
    \subfloat[\label{fig: IoU_T3}]{%
        \includegraphics[width=0.33\textwidth]{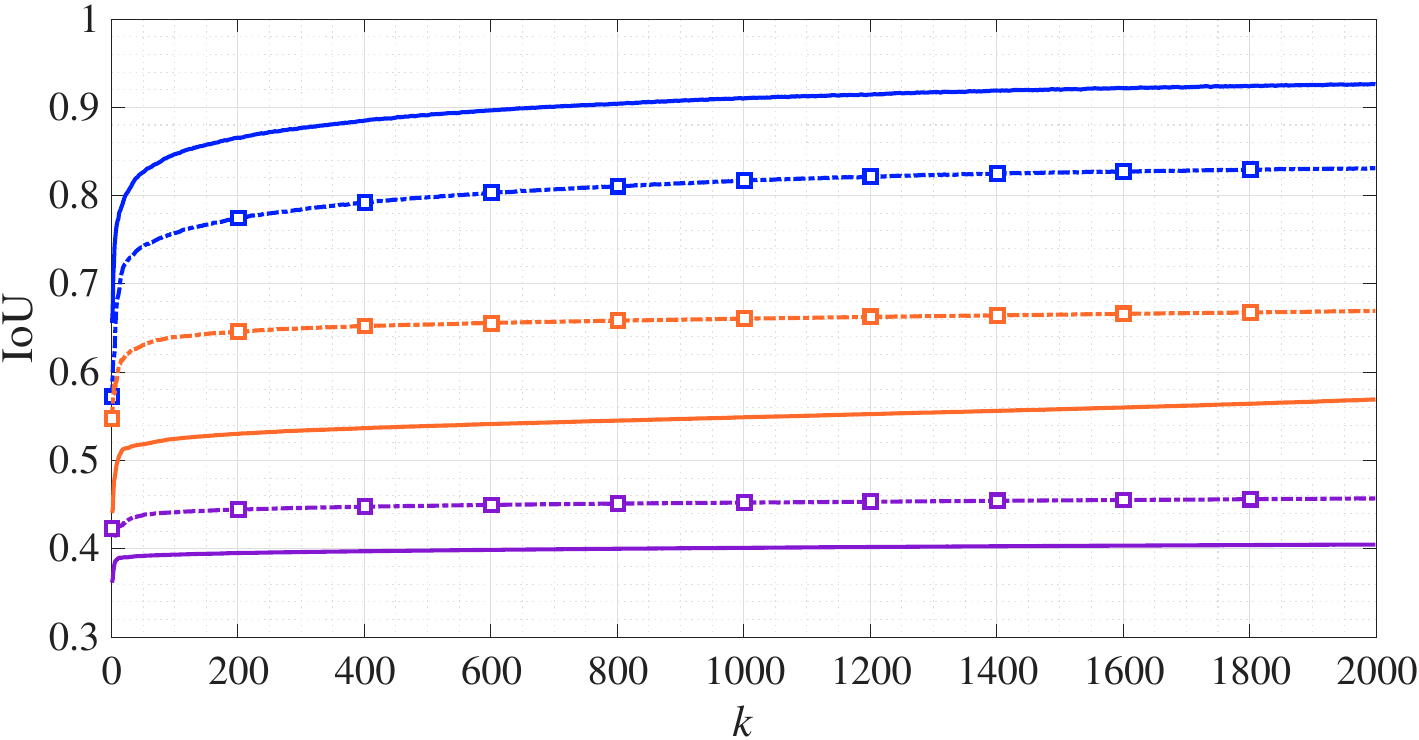}}
    \vspace{-0.0cm}
    \caption{\blue{\acp{iou} between the estimated and ground-truth \ac{exo} shapes versus time index $k$ for the proposed method and the \ac{rhm} baseline for the three \ac{exo} shapes, with $\Delta_k = 1$\,ms. (a) T1, (b) T2, and (c) T3.}}
    \label{fig: IoU_Res}
\end{figure*}\\
\textls[-6]{\blue{\indent Regarding the prior initialization, the \acp{rmse} of the estimated initial center position is given in \tref{tab: RMSE_Prior} for the proposed, \ac{rhm}-based, and measurement-only initializations. In the proposed and \ac{rhm}-based initializations, $n_s$ \acp{ekf} with different initial priors run in parallel, and the \ac{ekf} that minimizes the negative predictive log-likelihood in~\eqref{eq: cost} is selected to mitigate the effect of measurements originating from only a portion of the \ac{exo} contour. In contrast, the measurement-only baseline estimates the initial center position by averaging the $x$ and $y$ coordinates of the measurements obtained by the tailored \ac{2d} \ac{esprit} algorithm and is therefore independent of the filtering parameters. Since the resolved measurements are confined to the visible portion of the contour, their average is shifted toward the visible side, resulting in a biased initial center estimate that can degrade subsequent estimation performance. As shown in \tref{tab: RMSE_Prior}, both the proposed and \ac{rhm}-based initializations yield a lower \ac{rmse} than the measurement-only baseline for all shapes and trajectories. Their relative performance, however, varies with the \ac{exo} shape and trajectory, which determine the visible contour $\mcl{C}_{k}^{\mrm{FoV}}$ and thus the information available for estimating the initial center position. Although the \ac{rhm} baseline achieves a lower initial-center \ac{rmse} in some cases, the subsequent estimation accuracy further depends on how each method represents the contour and its uncertainty under limited measurements. The results below show the superiority of the proposed method in most cases.}}
\begin{figure*}[!t]
    \centering
    \subfloat[\label{fig: RMSE_T1}]{%
        \includegraphics[width=0.33\textwidth]{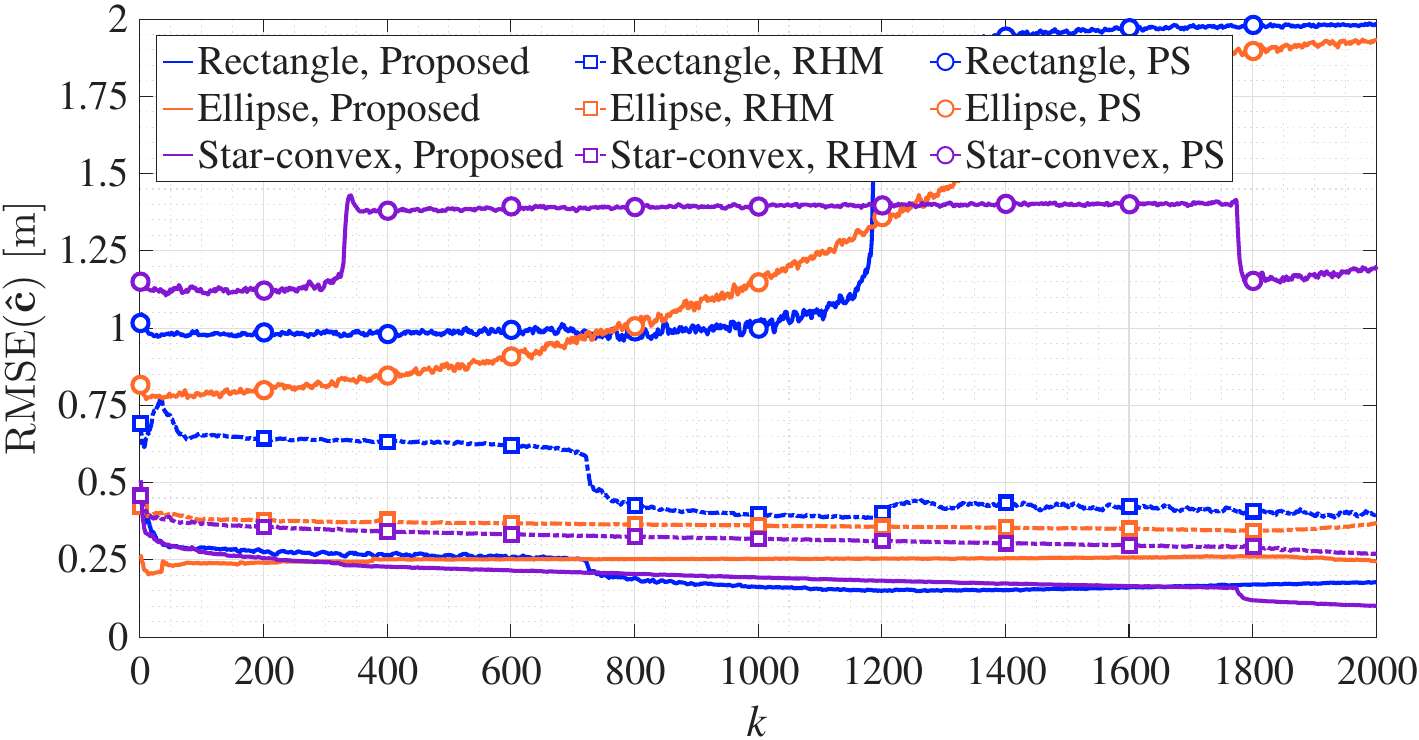}}
    \hfill
    \subfloat[\label{fig: RMSE_T2}]{%
        \includegraphics[width=0.33\textwidth]{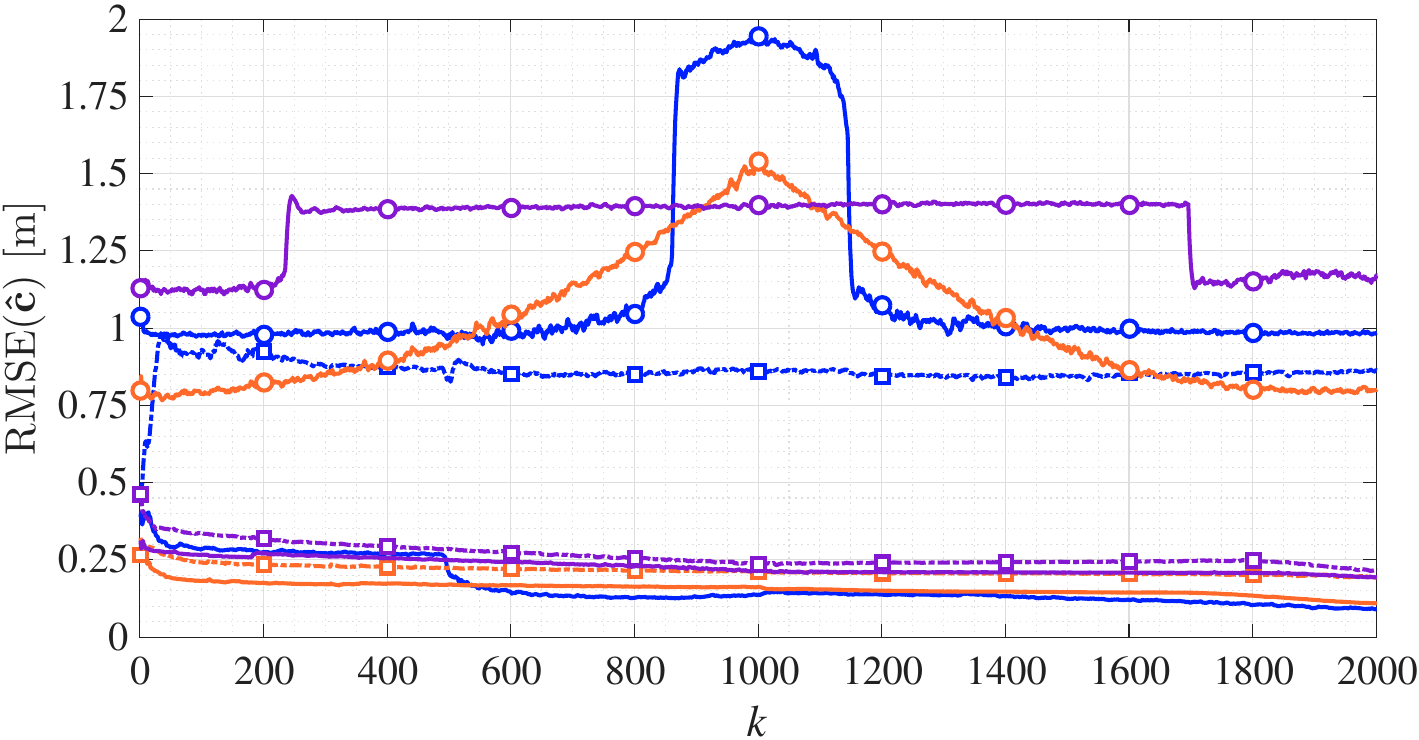}}
    \hfill
    \subfloat[\label{fig: RMSE_T3}]{%
        \includegraphics[width=0.33\textwidth]{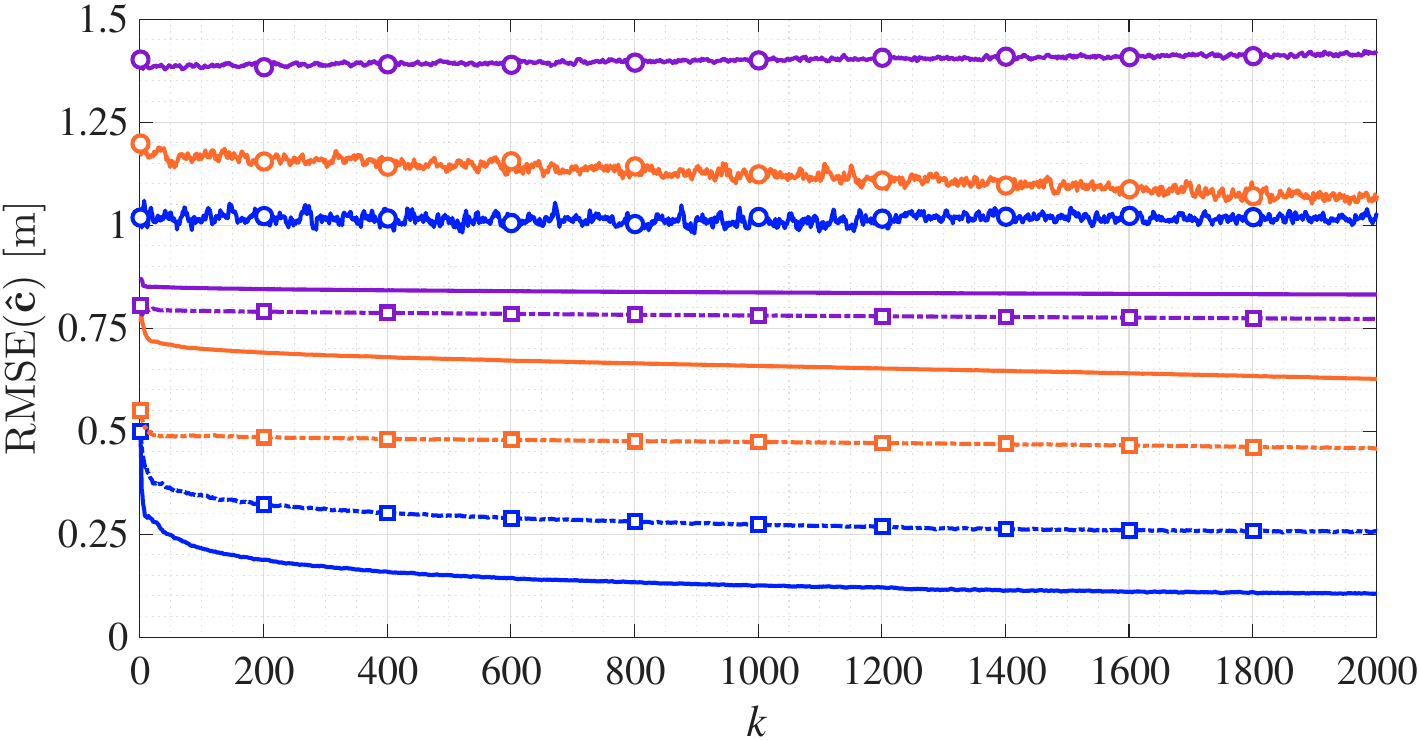}}
    \vspace{-0.0cm}
    \caption{\blue{\acp{rmse} of the \ac{exo} center-position estimate versus time index $k$ for the proposed method and the \ac{rhm} and \ac{ps} baselines for the three \ac{exo} shapes, with $\Delta_k = 1$\,ms. (a) T1, (b) T2, and (c) T3.}}
    \vspace{-1mm}
    \label{fig: RMSE_cp_pos}
\end{figure*}

\begin{table}[!t]
\vspace{1mm}
\caption{\blue{Average IoU for Different ExO Shapes, Trajectories, and Sampling Intervals}}
\label{tab: Varying_SR_AIoU}
\centering
\renewcommand{\arraystretch}{1.2}
\resizebox{0.99\columnwidth}{!}{%
\begin{tabular}{|c|c|ccc|ccc|ccc|}
\hline

\multirow{3}{*}{Shape}
& \multirow{3}{*}{Method}
& \multicolumn{9}{c|}{Average IoU} \\ \cline{3-11}

&
& \multicolumn{3}{c|}{$\Delta_k = 10$\,ms}
& \multicolumn{3}{c|}{$\Delta_k = 5$\,ms}
& \multicolumn{3}{c|}{$\Delta_k = 1$\,ms} \\

&
& T1 & T2 & T3
& T1 & T2 & T3
& T1 & T2 & T3 \\

\hline
\hline

\multirow{2}{*}{Rectangle}
& Proposed & $\mbf{0.742}$ & $\mbf{0.886}$ & $\mbf{0.664}$ & $\mbf{0.864}$ & $\mbf{0.888}$ & $\mbf{0.705}$ & $\mbf{0.859}$ & $\mbf{0.887}$ & $\mbf{0.901}$ \\
& RHM      & 0.481 & 0.728 & 0.623 & 0.743 & 0.730 & 0.681 & 0.684 & 0.806 & 0.808 \\

\hline
\hline

\multirow{2}{*}{Ellipse}
& Proposed & $\mbf{0.799}$ & $\mbf{0.722}$ & $\mbf{0.609}$ & $\mbf{0.893}$ & $\mbf{0.811}$ & $\mbf{0.680}$ & $\mbf{0.867}$ & $\mbf{0.843}$ & 0.548 \\
& RHM      & 0.663 & 0.627 & 0.561 & 0.774 & 0.681 & 0.615 & 0.816 & 0.837 & $\mbf{0.658}$ \\

\hline
\hline

\multirow{2}{*}{Star-convex}
& Proposed & $\mbf{0.748}$ & $\mbf{0.821}$ & 0.366 & $\mbf{0.877}$ & $\mbf{0.827}$ & 0.481 & $\mbf{0.862}$ & $\mbf{0.880}$ & 0.400 \\
& RHM      & 0.648 & 0.748 & $\mbf{0.400}$ & 0.850 & 0.784 & $\mbf{0.533}$ & 0.788 & 0.801 & $\mbf{0.451}$ \\

\hline

\end{tabular}%
}\vspace{-0.05cm}
\end{table}
\textls[-6]{\blue{\indent Building on this, \figref{fig: Shape_Est_Ress} presents the shape and trajectory estimation results obtained through the bistatic sensing pipeline for the three \ac{exo} shapes and trajectories, with the proposed prior initialization applied to both the proposed \ac{gp}-based method and the \ac{rhm} baseline. Therein, the two methods differ in their contour representation and measurement updates. The \ac{rhm} represents the radial function $f(\vartheta)$, which gives the distance from the \ac{exo} center to its contour at angle $\vartheta$, by a truncated Fourier series with harmonics in the frequency domain. The Fourier coefficients of the six harmonics, $13$ in total, are included in the state vector, and the number of harmonics affects shape reconstruction. Conversely, the proposed method estimates radial values at $D$ test angles in the angular domain, with their correlations and smoothness controlled by the covariance function in \eqref{eq: PSE}. The \ac{gp}-based updates depend on these correlations and the current state covariance, whereas Fourier coefficient updates can modify the radial function across the entire contour. As shown in \figref{fig: Shape_Est_Ress}, the proposed framework jointly estimates shape and trajectory under limited contour visibility while accounting for measurement and shape uncertainty. For instance, the proposed method reconstructs the star-convex shape in T1 more accurately than the \ac{rhm} baseline despite a slightly higher initial-center \ac{rmse}. Since both filters use the same measurements, kinematic model, and initialization procedure, this comparison indicates that initial-center error alone does not determine shape accuracy and suggests an advantage of the \ac{gp}-based contour representation and associated measurement updates in this scenario.}}\\
\textls[-6]{\blue{\indent To further assess shape estimation performance, the \ac{iou} results for $\Delta_k \!=\! 1$~ms are presented in \figref{fig: IoU_Res}. As illustrated in \frefs{fig: IoU_T1}{fig: IoU_T2}, the \ac{iou} of the proposed method for the rectangle and ellipse decreases toward the end of T1, whereas it remains relatively stable or increases in T2. Fewer resolved measurements toward the end of T1 limit the information available to the filter, whereas more resolved measurements along T2 allow the posterior mean function to better capture the \ac{exo} contour. For the star-convex shape, the \ac{iou} shows an overall increasing trend in both trajectories, with the proposed method outperforming the \ac{rhm} baseline. In T3, \figref{fig: IoU_T3} demonstrates accurate reconstruction of the rectangle, for which nearly half of the contour is visible. For the ellipse and star-convex shapes, limited contour coverage restricts the information available for initialization and subsequent estimation, which can make initial-center errors more challenging to correct during tracking. Consistent with this, for these two shapes, the \ac{rhm} baseline achieves a lower initial-center \ac{rmse} and a higher \ac{iou} than the proposed method, although both methods show limited reconstruction accuracy. In general, additional informative contour measurements can reduce the uncertainty in the posterior distribution $p(\mbf{x}_k \!\mid\! \hat{\mbf{p}}_{1:k}) \propto p(\hat{\mbf{p}}_k \!\mid\! \mbf{x}_k)\, p(\mbf{x}_k \!\mid\! \hat{\mbf{p}}_{1:k-1})$ during the measurement update. Thus, shape and trajectory affect the \ac{iou} through contour visibility and measurement availability. Furthermore, changes in the \ac{exo} position and heading angle relative to the sensing \ac{tx} and \ac{rx} can reduce the \ac{aoa} or delay separation between scattering points. This can cause errors in detecting the number of scattering points using the \ac{mdl} criterion or degrade the joint \ac{aoa}/delay estimates even when this number is correctly detected. Filtering accuracy therefore depends on reliable detection and accurate measurements; increasing the measurement count alone does not guarantee accurate reconstruction when the measurements are inaccurate. This agrees with~\cite{Baum2014}, which emphasizes that detailed shape estimation requires enough informative measurements with low noise relative to the \ac{exo} extent. In conclusion, accurate reconstruction is achievable under partial visibility when reliable measurements provide sufficient contour information. Accordingly, the reconstruction accuracy observed under sufficient contour coverage is consistent with the tailored bistatic sensing pipeline providing accurate and informative measurements for filtering.}}
\begin{figure*}[!t]
    \vspace{-1mm}
    \centering
    \subfloat[\label{fig: Rate_T1}]{%
        \includegraphics[width=0.33\textwidth]{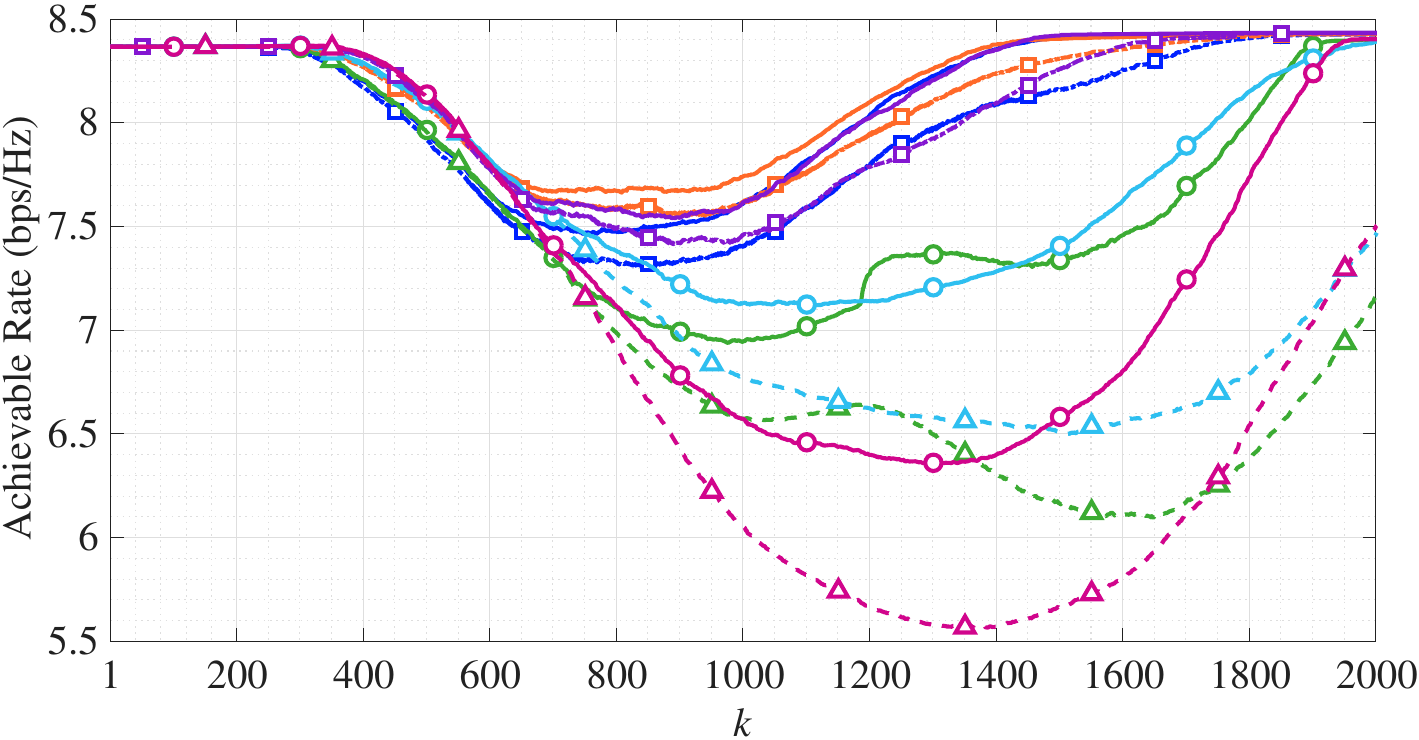}}
    \hfill
    \subfloat[\label{fig: Rate_T2}]{%
        \includegraphics[width=0.33\textwidth]{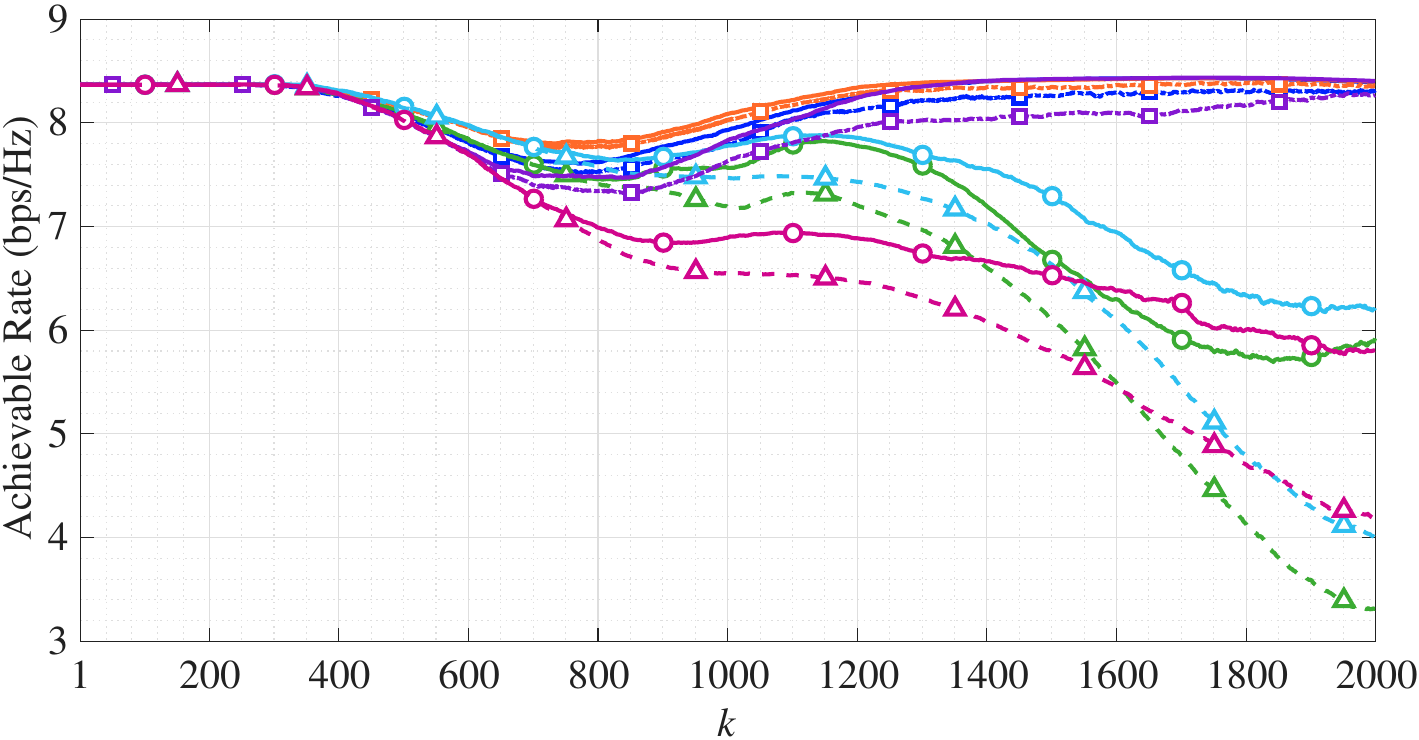}}
    \hfill
    \subfloat[\label{fig: Rate_T3}]{%
        \includegraphics[width=0.33\textwidth]{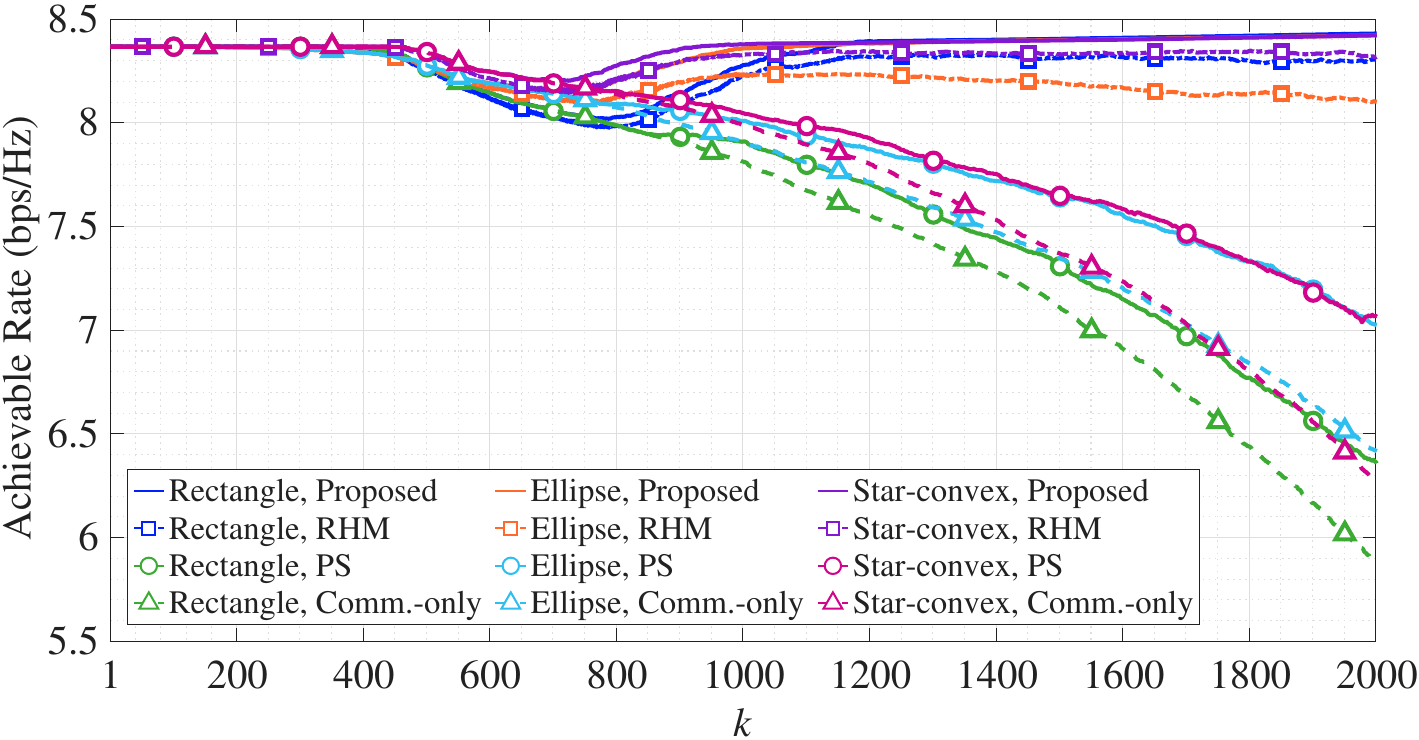}}
    \vspace{-0.0cm}
    \caption{\blue{Achievable rates computed using \eqref{eq: Rate} versus time index $k$ for the proposed environment-aware scheme and the \ac{rhm}, \ac{ps}, and communication-only baselines for the three \ac{exo} shapes, with $K_\mrm{dB} = 20$\,dB. (a) T1, (b) T2, and (c) T3.}}
    \label{fig: Rate_Ress}
\end{figure*}\\
\textls[-6]{\blue{\indent Moreover, \tref{tab: Varying_SR_AIoU} reports the average \ac{iou} of the proposed method and the \ac{rhm} baseline for varying sampling intervals $\Delta_k \!\in\! \{1, 5, 10\}$~ms, with a total observation time of $2$~s. Increasing $\Delta_k$ from $1$~ms to $10$~ms reduces the number of measurement updates from $2000$ to $200$ and increases the distance traveled by the \ac{exo} between consecutive updates, which can make tracking its kinematics more challenging. Nevertheless, at $\Delta_k = 5$~ms and $\Delta_k\!=\! 10$~ms, the proposed method outperforms the \ac{rhm} baseline in all cases except for the star-convex shape in T3, indicating that it retains a performance advantage with fewer measurement updates. In addition, reducing $\Delta_k$ does not consistently improve performance; for instance, the \ac{iou} of the proposed method for the ellipse in T3 does not increase steadily as $\Delta_k$ decreases, as limited contour information restricts shape estimation. Furthermore, the \ac{rhm} baseline achieves a higher \ac{iou} for the star-convex shape in T3 at all three intervals and for the ellipse in T3 at $\Delta_k \!=\! 1$~ms. For these two shapes in T3, restricted contour coverage limits the available information, and both methods achieve lower reconstruction accuracy than for the rectangle. In total, the proposed method outperforms the \ac{rhm} baseline in $23$ of the $27$ cases.}}\\
\textls[-6]{\blue{\indent In terms of trajectory estimation, \figref{fig: RMSE_cp_pos} shows the \acp{rmse} of the \ac{exo} center position estimate for all cases. In addition to the \ac{rhm} baseline, the proposed framework is compared with a \ac{ps} baseline, in which the measurements collected along the \ac{exo} contour are averaged to obtain a single measurement at each time step. Since the \ac{ps} baseline does not exploit contour information through \ac{gp}-based filtering, its performance is independent of the \ac{gp} parameter settings. For the same trajectory, the \ac{ps} baseline yields larger estimation errors than the proposed \ac{exo} model, as its single averaged measurement per time step may not accurately represent the \ac{exo} center position under partial contour visibility. By comparison, both the proposed \ac{exo} model and the \ac{rhm} baseline leverage the bistatic measurements originating from the \ac{exo} contour to infer the center position indirectly, allowing them to exploit information related to the \ac{exo} shape and trajectory. Beyond enabling reliable shape estimation, accurate center position estimates can support sensing-assisted beamforming in \ac{isac} systems, as demonstrated in~\cite{Du2023}. Furthermore, comparing the \ac{iou} results in \figref{fig: IoU_Res} with the center position \ac{rmse} results in \figref{fig: RMSE_cp_pos} illustrates the coupling between shape and trajectory estimation. Center position errors shift the reconstructed contour relative to the ground truth and can therefore reduce the \ac{iou}. Nevertheless, the proposed framework can still reconstruct the \ac{exo} shape itself accurately when the center position errors are small relative to the \ac{exo} dimensions. In addition, collecting informative measurements from a larger portion of the \ac{exo} contour could further improve both shape and trajectory estimation. Such measurements could be obtained through a multistatic sensing architecture, in which multiple sensing nodes observe the \ac{exo} from different positions. Extending the proposed framework to multistatic sensing therefore represents a promising direction for future research.}}
\subsection{\vspace{-0.01cm} Environment-aware Communication Results}
\textls[-6]{\blue{Finally, \figref{fig: Rate_Ress} presents the achievable rates of the proposed environment-aware communication scheme and the \ac{rhm}, communication-only, and \ac{ps} baselines for the three trajectories and \ac{exo} shapes. The communication-only baseline does not exploit \ac{exo} information, whereas the \ac{ps} baseline averages the contour measurements at each time step into a single position estimate for blockage prediction and handover decisions, following the position-based prediction principle in~\cite{Yu2023}. Both the proposed method and the \ac{rhm} baseline exploit the estimated shape and kinematic parameters to predict blockage and select the serving \ac{bs}. For each method, $\tilde{\kappa}_k$ in \eqref{eq: Rate} is obtained from its own prediction, namely the predicted \ac{exo} contour for the proposed method and the \ac{rhm} baseline and the predicted position for the \ac{ps} baseline. Across the evaluated scenarios, the proposed method generally achieves higher rates than the communication-only and \ac{ps} baselines, while the \ac{rhm} baseline provides similar or slightly lower rates.}}\\ 
\indent\textls[-6]{\blue{For the rectangular shape, the proposed, \ac{rhm}, and \ac{ps} methods trigger approximately $72$, $65$, and $9$ handovers along T1, respectively, and $48$, $72$, and $6$ along T2, on average over $10^4$ realizations. In T2, the proposed method generally achieves higher rates than the \ac{rhm} baseline with fewer handovers, highlighting that additional switching does not necessarily improve communication performance and that estimation errors can cause unnecessary switching. In T3, the proposed method and the \ac{rhm} baseline trigger approximately $17$ and $18$ handovers for the rectangle, $10$ and $8$ for the ellipse, and $5$ and $9$ for the star-convex shape, respectively. The \ac{ps} baseline triggers fewer than one handover on average for each shape, although its rates remain generally lower than those of the contour-based methods. Thus, fewer handovers alone do not indicate more accurate blockage prediction. In general, handover mitigates blockage when an alternative \ac{los} link is available, although rate loss can remain when both links are simultaneously blocked. In T3, the ellipse and star-convex shapes achieve slightly higher rates than the rectangle over part of the trajectory despite their less accurate reconstruction. This difference can arise as the \ac{iou} and center-position \ac{rmse} assess overall shape and position estimation accuracy, whereas blockage prediction depends on whether the predicted contour intersects the relevant \ac{los} segment. Moreover, different \ac{exo} shapes can produce different blockage intervals; therefore, sensing and communication performance need not follow the same ordering across shapes. This distinction is supported by the communication-only baseline, which does not use \ac{exo} information for \ac{bs} selection and also yields lower rates for the rectangle than for the other two shapes in T3. These results highlight the benefit of \ac{exo} shape information for environment-aware communication in \ac{isac} systems, particularly at \ac{mmWave} bands, where communication relies predominantly on \ac{los} links.}}
\vspace{0.5mm}\subsection{Further Discussion and Future Work}
\textls[-6]{\blue{The above results demonstrate the viability of \ac{ofdm}-based \ac{exo} sensing, while resource allocation could be further optimized to balance shape estimation and communication performance. The \ac{gp} hyperparameters could be tuned by maximizing the marginal likelihood~\cite{Rasmussen2008} or, within the \ac{ekf} framework, the approximate accumulated predictive log-likelihood, analogous to \eqref{eq: cost}~\cite{Sarkka2013}. In addition, alternative shape models, application-specific statistical measurement models, and more accurate \ac{exo} shape approximations can be investigated to reduce model mismatch. Importantly, multistatic sensing could alleviate the visibility limitations of bistatic sensing by providing measurements from a larger portion of the \ac{exo} contour. Finally, the impact of environmental clutter on shape estimation should be investigated, and the environmental awareness enabled by \ac{exo} sensing could be further exploited to estimate and mitigate clutter.}}
\section{Conclusion}
\label{section_6}
\textls[-8]{\blue{Emerging \ac{6G} wireless networks are expected to achieve enhanced environmental awareness through high-resolution sensing capabilities that resolve multiple scattering points distributed along a physical object, motivating the adoption of extended object (ExO) models beyond the conventional point-scatterer assumptions. This article presented a new and complete \ac{exo} sensing framework for communication-centric, \ac{ofdm}-based \ac{isac} systems, where position measurements of multiple scattering points along the \ac{exo} contour were acquired through bistatic BS-BS sensing using paired \ac{aoa}/delay estimates obtained from a tailored \ac{2d} unitary \ac{esprit} algorithm
, and subsequently used for joint shape and trajectory estimation within the devised \ac{gp}-based \ac{ekf} framework. The challenge of prior initialization under partial contour visibility was also addressed, and additionally, a measurement noise covariance approximation was formulated building on the analytically derived \ac{fim}. Furthermore, the estimated \ac{exo} shape and kinematic parameters were exploited to improve communication reliability in an \ac{mmWave} \ac{isac} scenario through proactive \ac{los} blockage mitigation. The results show that, depending on the \ac{exo} shape and trajectory, multiple scattering points can be resolved along the contour, enabling accurate shape estimation, and that the proposed framework outperforms the baseline methods in most evaluated cases. These findings highlight the benefit of \ac{exo} models for environmental awareness through shape inference and for supporting reliable communication in future \ac{isac} systems. Future work includes developing multistatic \ac{exo} sensing frameworks for larger contour coverage, while also extending the studies to cluttered environments and more complete evaluations of the physical sensing parameter estimation accuracy.}}
\vspace{-0.2cm}
\appendices
\section{Derivation of \ac{fim} for $\mbf{R}\!^\mrm{p}_{k,\ell}$ }
\vspace{-0.1cm}
\label{app: A}
 Based on \eqref{eq: FIM_ii}, the $(i,j)$-th entry of the \ac{fim}, where $i,j \in \{1,\hdots,6\}$, is defined as
\begin{align}
   &\mcl{I}({\eta}_\kl^{i}, {\eta}_\kl^{j}) = \nonumber\\
   &\frac{1}{\widetilde{\sigma}^2_{w_s}} \sum_{m = 0}^{M_s - 1}\sum_{n = 0}^{N_a -1}\; \mbb{E}\lb{\pdd{}{{\eta}_\kl^i \pd {\eta}_\kl^j}\lVert\mbf{\widetilde{h}}^\kl_{n,m} - \varrho_\kl \mbf{e}_\kl\rVert ^2}, 
   \label{eq: Meas_llhood_1}
\end{align}
where $ \varrho_\kl = \beta_\kl e^{-j2\pi n\Delta_f \tau_\kl} e^{j2\pi mT_s f_{\mrm{D}_\kl}}$, and $\mbf{e}_\kl = \mbf{a}_\rx(\theta_\kl)\mbf{a}_\tx^H(\phi_\kl)\mbf{f}^s_\tx = \mbf{a}_\rx(\theta_\kl)\xi_\kl$ in which $\xi_\kl = \mbf{a}_\tx^H(\phi_\kl)\mbf{f}^s_\tx \in \mbb{C}$.
For clarity, the term inside \eqref{eq: Meas_llhood_1} can be rewritten by omitting terms that do not contribute to the \ac{fim} derivation, which is
\begin{align}
    &\lVert\mbf{\widetilde{h}}^\kl_{n,m} - \varrho_\kl \mbf{e}_\kl\rVert^2 = \lp{\mbf{\widetilde{h}}^\kl_{n,m} - \varrho_\kl\mbf{e}_\kl}^H\lp{\mbf{\widetilde{h}}^\kl_{n,m} - \varrho_\kl\mbf{e}_\kl} \nonumber\\
    &= \lvert \beta_\kl \rvert^2 \mbf{e}_\kl^H \mbf{e}_\kl - \mbf{\widetilde{h}}_{n,m}^\klh \varrho_\kl\mbf{e}_\kl - \varrho_\kl^\ast\mbf{e}_\kl^H\mbf{\widetilde{h}}^\kl_{n,m}.
\end{align}
The non-zero elements of the FIM are then expressed as
\begin{subequations}
\label{eq: FIM_Drvs}
    \begin{align}
        \mcl{I}(\beta^\mrm{R}_\kl, \beta^\mrm{R}_\kl) &= \mcl{I}(\beta^\mrm{I}_\kl, \beta^\mrm{I}_\kl) = \frac{2M_sN_a}{\widetilde{\sigma}^2_{w_s}} \lVert\mbf{e}_\kl\rVert^2,\\
        \mcl{I}(f_{\mrm{D}_\kl}, f_{\mrm{D}_\kl}) &= 
        \frac{4 \pi ^2 T^2_\mrm{s} M_s \lp{M_s - 1}\lp{2M_s - 1}  N_a }{3\widetilde{\sigma}^2_{w_s}}\nonumber\\&\times \delta_\kl\sigma^2_\mrm{RCS}  \lVert \mbf{e}_\kl \rVert^2,\\
       \mcl{I}(f_{\mrm{D}_\kl}, \phi_\kl) &= \frac{2\pi T_\mrm{s}  \lp{M_s - 1}M_sN_a N_\rx}{\widetilde{\sigma}^2_{w_s}} \delta_\kl\sigma^2_\mrm{RCS}\nonumber\\ &\times\Im\lc{\xi^{\ast}_\kl \dot{\xi}_\kl},\\
        \mcl{I}(f_{\mrm{D}_\kl}, \tau_\kl) &= -\frac{2\pi^2T_\mrm{s}\Delta_f  \lp{M_s - 1}\lp{N_a-1}M_sN_a}{\widetilde{\sigma}^2_{w_s}} \nonumber\\ &\times  \delta_\kl\sigma^2_\mrm{RCS} \lVert \mbf{e}_\kl \rVert^2,\\
        \mcl{I}(f_{\mrm{D}_\kl}, \theta_\kl) &= \frac{2\pi T_\mrm{s}  \lp{M_s - 1}M_sN_a}{\widetilde{\sigma}^2_{w_s}} \delta_\kl\sigma^2_\mrm{RCS}\lvert \xi_\kl \rvert ^2\nonumber\\ &\times\Im\lc{\mbf{a}^H_\rx \mbf{\dot{a}}_\rx},\\
        \mcl{I}(\phi_\kl, \phi_\kl) &= -\frac{2 M_s N_a N_\rx}{\widetilde{\sigma}^2_{w_s}}\delta_\kl\sigma^2_\mrm{RCS} \Re\lc{\xi_\kl^\ast \Ddot{\xi}_\kl},  \\
        \mcl{I}(\phi_\kl, \tau_\kl) &= -\frac{2\pi \Delta_f M_s\lp{N_a-1}N_a}{\widetilde{\sigma}^2_{w_s}} \delta_\kl\sigma^2_\mrm{RCS} N_\rx \nonumber\\ &\times \Im\lc{\xi^{\ast}_\kl \dot{\xi}_\kl},\\
        \mcl{I}(\phi_\kl, \theta_\kl) &= -\frac{2M_sN_a}{\widetilde{\sigma}^2_{w_s}} \delta_\kl\sigma^2_\mrm{RCS} \Re\lc{\xi_\kl^\ast \mbf{a}^H_\rx \mbf{\dot{a}}_\rx \dot{\xi}_\kl},\\
        \mcl{I}(\tau_\kl, \tau_\kl) &= \frac{4\pi^2\Delta^2_f M_s N_a \lp{N_a - 1}\lp{2N_a - 1} }{3\widetilde{\sigma}^2_{w_s}}\delta_\kl\nonumber\\ &\times \sigma^2_\mrm{RCS}\lVert\mbf{e}_\kl\rVert^2,\\
        \mcl{I}(\tau_\kl, \theta_\kl) &= -\frac{2\pi \Delta_f M_s\lp{N_a-1}N_a}{\widetilde{\sigma}^2_{w_s}}  \delta_\kl\sigma^2_\mrm{RCS} \lvert \xi_\kl \rvert^2 \nonumber\\
        &\times \Im\lc{\mbf{a}^H_\rx \mbf{\dot{a}}_\rx},\\
        \mcl{I}(\theta_\kl, \theta_\kl) &=  -\frac{2M_sN_a}{\widetilde{\sigma}^2_{w_s}}  \delta_\kl\sigma^2_\mrm{RCS} \lvert\xi_\kl\rvert^2 \Re\lc{\mbf{a}^H_\rx \mbf{\Ddot{a}}_\rx},
    \end{align}
\end{subequations}
\textls[-6]{where $\bs{\rho}_\kl = \dot{\xi}_\kl \mbf{a}_\rx(\theta_\kl) \in \mbb{C}^{N_\rx \times 1}$ and $\dot{\xi}_\kl = \mbf{\dot{a}}^H_\tx(\phi_\kl)\mbf{f}^s_\tx \in \mbb{C}$. Since $\mbf{a}_\tx(\phi_\kl) = e^{j \pi \sin(\phi_\kl) \mbf{n}_\tx}$, its derivative is given by $\mbf{\dot{a}}_\tx(\phi_\kl) = j\pi \cos(\phi_\kl)\, \mbf{n}_\tx \odot \mbf{a}_\tx(\phi_\kl)$. Furthermore, $\Ddot{\xi}_\kl = \mbf{\Ddot{a}}^H_\tx(\phi_\kl)\mbf{f}^s_\tx \in \mbb{C}$, where the second-order derivative of $\mbf{a}_\tx(\phi_\kl)$ is given by $(-j\pi \sin(\phi_\kl)\,\mbf{n}_\tx - \pi^2 \cos^2(\phi_\kl)(\mbf{n}_\tx \odot \mbf{n}_\tx)) \odot \mbf{a}_\tx(\phi_\kl)$. The same expressions apply to $\mbf{a}_\rx(\theta_\kl)$. Upon substituting the results in \eqref{eq: FIM_Drvs}, the \ac{fim} is constructed by exploiting its symmetry property.}
\vspace{-0.1cm}
\section{Derivation of Jacobian Matrix  $\mbf{T}_{\Phi}$}
\label{app: B}
The elements of $\mbf{T}_{\Phi}$ are given by
\begin{subequations}
    \begin{align}
        \pdl{\tau_\kl}{x_{k,\ell}} &= \frac{1}{c}\lp{\frac{x_\kl - x_\tx}{\dtx} + \frac{x_\kl - x_\rx}{\drx}}, \\
        \pdl{\tau_\kl}{y_{k,\ell}} &= \frac{1}{c}\lp{\frac{y_\kl - y_\tx}{\dtx} + \frac{y_\kl - y_\rx}{\drx}},\\
        \pdl{\theta_\kl}{x_{k,\ell}} &= \frac{y_\kl - y_\rx}{\lp{\drx}^2}, \\
        \pdl{\theta_\kl}{y_{k,\ell}} &= \frac{x_\rx - x_\kl}{\lp{\drx}^2},
    \end{align}
\end{subequations}
where $\tau_\kl = \frac{\lVert \mbf{p}_\kl - \mbf{p}_\tx \rVert + \lVert \mbf{p}_\rx - \mbf{p}_\kl \rVert}{c}$.
\vspace{-0.1cm}
\bibliographystyle{IEEEtran}
\bibliography{ref}
\end{document}